%% file: main.tex
\documentclass[11pt,a4paper]{article}
\usepackage[T1]{fontenc}
\usepackage{lmodern,microtype,amsmath,amssymb,mathrsfs,booktabs,graphicx}
\usepackage[hmargin=25mm,vmargin=25mm]{geometry}
\usepackage{indentfirst,placeins,flafter,fancyvrb}
\usepackage[font=small,labelfont=bf,labelsep=period,justification=raggedright,singlelinecheck=false]{caption}
\usepackage[numbers,sort,compress]{natbib}

\usepackage[hidelinks]{hyperref}
\providecommand{\doi}[1]{doi:~\href{https://doi.org/#1}{{\urlstyle{rm}\nolinkurl{#1}}}}
\hypersetup{
  pdftitle={Frequency-selective initial-value calculation of Alfvén eigenmodes and quasimodes with arbitrary fast-ion distributions},
  pdfauthor={Zeyu Cai, Yutian Ren, Huasheng Xie, Chang Liu}
}
\graphicspath{{figures/}}
\newcommand{\HH}{\mathcal H}
\newcommand{\TT}{\mathscr T}
\newcommand{\Shat}{\widehat S}
\newcommand{\Uk}{\widetilde U}
\newcommand{\iu}{\mathrm{i}}
\newcommand{\dd}{\,\mathrm{d}}
\newcommand{\srate}{\mathrm{s}^{-1}}
\newcommand{\apar}{A_{\parallel}}
\newcommand{\bhat}{\boldsymbol b_0}
\newcommand{\secref}[1]{Section~\ref{#1}}
\DeclareFontFamily{T1}{lmtitle}{}
\DeclareFontShape{T1}{lmtitle}{m}{n}{<-> ec-lmr12}{}
\title{%
  \microtypesetup{expansion=false}\fontfamily{lmtitle}\selectfont
  Frequency-selective initial-value calculation\\
  of Alfvén eigenmodes and quasimodes\\
  with arbitrary fast-ion distributions}
\newcommand{\contactmark}{\hyperlink{author-correspondence}{\textasteriskcentered}}
\author{%
  Zeyu Cai\textsuperscript{1,2}, Yutian Ren\textsuperscript{1},
  Huasheng Xie\textsuperscript{2\contactmark}, Chang Liu\textsuperscript{1\contactmark}\\[0.6ex]
  \small\textsuperscript{1}\,School of Physics, Peking University, Beijing 100871, China\\
  \small\textsuperscript{2}\,Beijing VeloAlpha Technology Co., Ltd., Beijing 100080, China%
}
\date{}

\begin{document}
\maketitle
{\renewcommand{\thefootnote}{\fnsymbol{footnote}}%
 \footnotetext[1]{\hypertarget{author-correspondence}{}%
   \href{mailto:huashengxie@gmail.com}{huashengxie@gmail.com} (H.~Xie),
   \href{mailto:changliu@pku.edu.cn}{changliu@pku.edu.cn} (C.~Liu).}}
\begin{abstract}
\noindent\hspace*{2em}Coherent Alfvén modes can resonate with fast ions in fusion plasmas and affect their transport. Physical-time initial-value simulations favour the branch with the largest net growth rate, making it difficult to separate subdominant modes with similar mode numbers. Here we construct an alternative discrete evolution in which a selected weaker mode can dominate within a few steps while retaining the complex spatial amplitude excited by the original perturbation. Compared with classical frequency-domain eigenvalue calculations, this alternative initial-value method recovers both discrete eigenmodes and quasimodes associated with the continuum within a single formulation that accounts for damping consistently. Our code KIMEX (Kinetic Initial-value Mode EXtraction) accepts arbitrary tabulated fast-ion distributions and is robust to the levels of numerical noise. We demonstrate the method on a toroidicity-induced Alfvén eigenmode benchmark, a strongly Landau-damped ion-acoustic wave, and a realistic tokamak equilibrium with strong neutral beam injection. In the tokamak case, the method resolves both the dominant beta-induced Alfvén eigenmodes and a candidate subdominant low-frequency mode.
\end{abstract}

\section{Introduction}\label{sec:intro}

Understanding how coherent plasma instabilities interact with energetic particles is central to predicting confinement in fusion plasmas. In high-temperature tokamaks and stellarators, energetic ions can resonantly drive a wide range of Alfvén modes. Neutral beam injection supplies the energetic ions that drive these modes in many experiments. Fusion-born alpha particles can also drive Alfvén eigenmodes, as observed in deuterium--tritium plasmas in JET \cite{fitzgerald2023alpha}. Once excited, the modes can in turn alter the fast-ion population \cite{heidbrink2007,ogawa2012}. Redistribution and loss can degrade fast-ion confinement and limit the energetic-ion pressure gradients that a discharge can sustain. Alfvén modes can also generate zonal flows or currents through nonlinear coupling. In some regimes the resulting zonal fluctuations may suppress thermal microturbulence, as suggested by JET measurements that link an Alfvén-driven zero-frequency fluctuation to reduced ion heat diffusivity \cite{chen2012zonal,ruizruiz2025zonal}. Rapidly identifying which modes are likely to be excited and assessing their effects on transport can therefore inform experimental campaign planning and magnetic configuration optimisation for both tokamaks and stellarators.

Magnetic geometry shapes the Alfvén spectrum, and the energetic ions that resonate with each branch determine which modes can be driven. In tokamaks, toroidicity, ellipticity and higher-order shaping open gaps in the shear Alfvén continuum that can support discrete eigenmodes. In stellarators, coupling between toroidal harmonics gives rise to additional mode families \cite{itpa,kramer1998,paul2025,kolesnichenko2018}. Reversed-shear and beta-induced Alfvén eigenmodes illustrate how magnetic shear and plasma compressibility further shape the tokamak spectrum \cite{breizman2003,vanzeeland2006,bao2023mas}. Several Alfvén branches can coexist in the same discharge, as observed experimentally \cite{tinguely2022}, and each can resonate with a different subset of the energetic ions.
Alongside discrete eigenmodes, coherent oscillations can arise from the interplay between energetic particle drive and coupling to a continuum. This interplay can excite quasimodes, which can appear as poles of the analytically continued response. In a collisionless kinetic plasma, particles streaming at different velocities can lose phase coherence, producing Landau damping \cite{landau,vankampen,cheng}, as observed in ion-acoustic waves \cite{wong1964}. The quasimode response can then decay at a finite rate. For the oscillation to grow, the resonant drive from energetic particles must overcome that damping.

Coherent modes excited by energetic particles can be studied computationally in two ways. The first uses frequency-domain eigenvalue solvers to target individual mode branches. These solvers discretise the governing eigenvalue problem and can recover isolated discrete eigenmodes near a chosen frequency. Codes such as LIGKA and extended versions of MAS can include the energetic particle response nonperturbatively, so the real frequency and the growth or damping rate follow from the same coupled calculation \cite{ligka,bao2023mas,guo2026mas}. However, quasimodes pose an additional challenge because a direct discretisation must handle the continuum resonance, which is singular in the ideal MHD limit \cite{bowden2015}. A further challenge for eigenvalue solvers is incorporating realistic fast-ion distributions. Transport codes such as NUBEAM \cite{nubeam} can provide tabulated distributions on phase space that contain numerical noise. These distributions may need to be smoothed before use in calculations that depend on their local gradients \cite{liufishbone}.

The second approach uses initial-value simulations that couple guiding-centre or full-orbit kinetic equations to Maxwell's equations or an MHD field model. Global gyrokinetic codes represent the distribution with particles in ORB5 or on a phase-space grid in GENE-X \cite{lanti2020orb5,genex}. Hybrid codes couple kinetic energetic particles to MHD fields in M3D-C1-K or gyrokinetic thermal and energetic ions to fluid electrons in cuGMEC \cite{m3dc1k,cugmec}. For a given energetic particle distribution, the fastest-growing modes usually dominate the simulated response and are therefore straightforward to identify. Resolving more slowly growing or damped modes may require choosing the initial perturbation carefully or applying a filter during the evolution to change the relative prominence of the modes \cite{garnaud}. These strategies can have difficulty separating modes with similar spatial structures. When a filter is applied, it is also necessary to establish whether the filtered evolution preserves the physical properties of the mode being measured. In quantum scattering, Neumaier and Mandelshtam showed how to recover complex resonance energies by propagating a wave packet in discrete pseudotime and fitting the resulting correlation function \cite{neumaier2001}.

\begin{figure}[!htb]
 \centering\includegraphics[width=\linewidth]{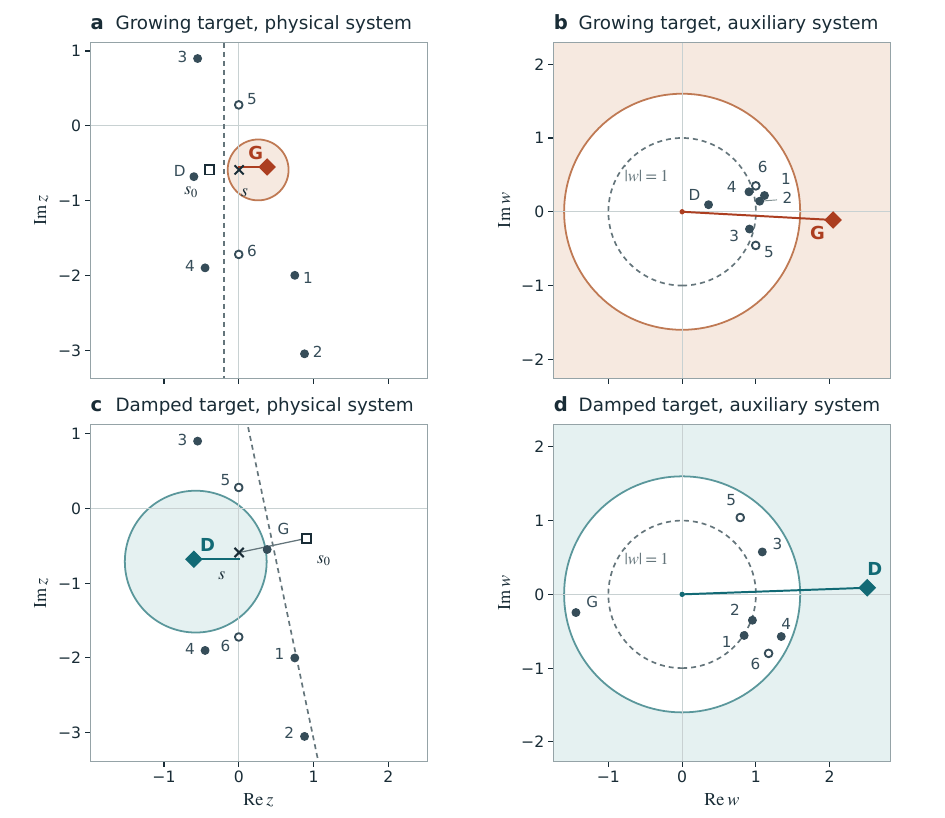}
 \caption{The same eight modes in physical time and after auxiliary steps. The horizontal position of each pole \(z=\gamma-\iu\omega_r\) gives its physical growth rate (a,c). The radius of its image \(w=(z-s_0)/(z-s)\) gives its amplitude gain per auxiliary step (b,d). Both rows use a common frequency unit and solve point \(s=0.005-0.59\iu\) (cross). With \(s_0=-0.392-0.59\iu\) (square), the slowest-growing mode G has the largest gain per step, \(2.05\). Moving \(s_0\) to \(0.91-0.40\iu\) gives the most strongly damped mode D a gain of \(2.51\), followed by G at \(1.46\). The D-to-G amplitude ratio then grows fifteenfold in five steps. The dashed perpendicular bisector of the segment joining \(s\) and \(s_0\) maps to the unit circle. Shading marks \(|w|>1.6\), and open circles denote physically neutral poles.}
 \label{fig:map}
\end{figure}

In this work, we construct a frequency-selective evolution for the same initial perturbation as the physical system. A generalised Cayley map converts the physical factor \(e^{z_jt}\) of an isolated simple pole into a factor \(w_j^k\) after \(k\) auxiliary steps, preserving the complex spatial amplitude. The map builds on the continuous and discrete correspondence of Guo and Zwart \cite{guozwart}. An estimated frequency guides the choice of map, and the inverse map recovers the physical frequency and growth or damping rate from the fitted multiplier. Figure~\ref{fig:map} illustrates how tuning the map can make a physically damped contribution gain on an instability. Our solver, KIMEX, couples drift-kinetic ions to massless fluid electrons. It obtains the perturbed ion charge and current from moments of a generating function weighted by the distribution on real guiding-centre phase space. This formulation uses the tabulated distribution directly, including for damped targets, without taking its velocity derivatives or evaluating it at complex momentum.

This paper is organized as follows. Section~\ref{sec:model} presents the governing equations for the drift-kinetic ions and fluid electrons in the simulation model. Section~\ref{sec:method} constructs the auxiliary initial-value problem using a generalised Cayley transformation. It explains how to select a target frequency to isolate the desired mode, recover its physical frequency and growth rate, and preserve its complex spatial structure. Section~\ref{sec:cases} presents three applications of the code. The first is the ITPA benchmark for a toroidicity-induced Alfvén eigenmode (TAE). The second demonstrates how to resolve a Landau-damped ion-acoustic quasimode in the presence of two beam instabilities. The third uses a DIII-D equilibrium and a NUBEAM fast-ion distribution to isolate a subdominant low-frequency core mode from competing beta-induced Alfvén eigenmodes (BAEs) at the same toroidal mode number. Section~\ref{sec:end} summarizes the findings and discusses the limits of the physical model.

\FloatBarrier
\input{sections/model}
\input{sections/transformation}
\section{Verification and application}\label{sec:cases}
\input{sections/itpa}
\FloatBarrier
\input{sections/cylinder}
\FloatBarrier
\input{sections/d3d}
\FloatBarrier
\input{sections/conclusion}
\clearpage
\appendix
\input{sections/appendix-theory}
\clearpage
\input{sections/appendix-runs}
\FloatBarrier
\bibliographystyle{unsrtnat}
\bibliography{references}
\end{document}

%% file: sections/model.tex
\section{Physical model and linear response}\label{sec:model}

\subsection{Governing equations}\label{sec:physics}
To compute the charge and current driven by a perturbation, we follow drift-kinetic ions and couple their moments to massless fluid electrons in a prescribed equilibrium \((\boldsymbol B_0=B_0\bhat,\phi_0)\). The first-order perturbation state is
\[
 U=\bigl((S_s)_s,\,\phi,\,\apar,\,\chi,\,\partial_t\chi,\,
                \delta n_e,\,\delta u_{\parallel e},\,\delta T_e\bigr).
\]
Each ion species has a generating function \(S_s(\boldsymbol R,p_\parallel,\mu,t)\) on guiding-centre phase space and a prescribed distribution \(F_{0s}(\boldsymbol R,p_\parallel,\mu)\). The remaining entries are fields in configuration space. The scalar \(\chi\) generates the perpendicular vector potential. Its time derivative enters the inductive electric field and is retained as a separate variable for ion polarization. The electromagnetic perturbations are
\begin{equation}\label{eq:fields}
 \boldsymbol A=\apar\bhat+\boldsymbol A_\perp,\qquad
 \boldsymbol A_\perp=\bhat\times\nabla\chi,\qquad
 \delta\boldsymbol E=-\nabla\phi-\partial_t\boldsymbol A,\qquad
 \delta\boldsymbol B=\nabla\times\boldsymbol A .
\end{equation}
The equilibrium Hamiltonian \(H_{0s}=p_\parallel^2/(2m_s)+\mu B_0+q_s\phi_0\) defines the orbit derivative \(D_{0s}=\partial_t+\{\cdot,H_{0s}\}_{0s}\) through the guiding-centre bracket \(\{\cdot,\cdot\}_{0s}\). Along each orbit the perturbed Hamiltonian \(H_{1s}\) drives \(S_s\), which generates the canonical distribution perturbation \(f_{1s}\),
\begin{equation}\label{eq:generator}
 \begin{aligned}
 D_{0s}S_s&=H_{1s}
   =q_s\phi-\frac{q_s p_\parallel}{m_s}\apar
     +\mu\bhat\cdot\delta\boldsymbol B
     -q_s\boldsymbol A_\perp\cdot\dot{\boldsymbol R}_{0s},\\
 f_{1s}&=\{S_s,F_{0s}\}_{0s},\qquad
 \dot{\boldsymbol R}_{0s}=\{\boldsymbol R,H_{0s}\}_{0s}.
 \end{aligned}
\end{equation}
The one-dimensional electrostatic limit makes the displacement generated by \(S\) explicit. Write \(p=mv\), take a Fourier component \(e^{\iu kx}\), and set \(D=\partial_t+\iu kv\). Equation~\eqref{eq:generator} gives \(DS=q\phi\). The canonical displacements in position and velocity are precisely the variables \(\xi,\eta\) of Xie and Zhao \cite{xiezhao} for compatible initial data,
\[
 \xi=\partial_p S,\qquad \eta=-\iu k S/m,\qquad
 D\xi=\eta,\qquad D\eta=qE/m,\qquad E=-\iu k\phi .
\]
Here \(\partial_v\eta+\iu k\xi=0\). For a homogeneous distribution written per unit velocity, the perturbed number density follows by integrating \(\delta f=-\iu kF_0\xi-\partial_v(F_0\eta)\). With vanishing boundary flux this gives \(\delta n=-\iu k\int F_0(v)\xi(v,t)\dd v\), valid also for a table with jumps in the weak sense. In the noise test of Xie and Zhao \cite{xiezhao}, the field initially followed the damping seen for a smooth distribution. At later times the resonant velocity width, of order \(1/(|k|t)\), resolved the bin-scale fluctuations and the two fields diverged. In three dimensions \(S_s\) generates the corresponding guiding-centre displacements \(\{\boldsymbol R,S_s\}_{0s}\) and \(\{p_\parallel,S_s\}_{0s}\) at fixed \(\mu\) \cite{brizard2018}.

Each species contributes a perturbed charge density to quasineutrality and a perturbed current density to Ampère's law, which we test in the two vector-potential directions of Eq.~\eqref{eq:fields},
\begin{equation}\label{eq:fieldbalance}
 \begin{aligned}
  \int \psi^*\Big(\sum_s\rho_{s1}+q_e\,\delta n_e\Big)\dd V&=0,\\
  \int(\nabla\times\boldsymbol a)^*\cdot\frac{\delta\boldsymbol B}{\mu_0}\,\dd V
     &=\int \boldsymbol a^*\cdot
           \Big(\sum_s\boldsymbol J_{s1}+q_e\,\delta\boldsymbol\Gamma_e\Big)\dd V .
 \end{aligned}
\end{equation}
Here \(q_e<0\), \(\psi\) tests quasineutrality and \(\boldsymbol a=a_\parallel\bhat\) or \(\bhat\times\nabla\xi\) tests Ampère's law. Alongside the \(f_{1s}\) moments of \secref{sec:numerical-f0}, the ion sources include polarization, magnetization and the field dependence of the guiding-centre coordinates [Eq.~\eqref{eq:ionsources}].

For massless electrons with scalar pressure \(p_e=n_eT_e\), define the particle flux \(\boldsymbol\Gamma_e=n_e\boldsymbol v_e\) and the diamagnetic heat flux \(\boldsymbol Q_*\) by
\begin{equation}\label{eq:electronflux}
 \boldsymbol v_e=u_{\parallel e}\boldsymbol b+
     \frac{\boldsymbol E\times\boldsymbol b}{B}
    +\frac{\boldsymbol b\times\nabla p_e}{q_en_eB},
 \qquad
 \boldsymbol Q_*=\frac{5p_e}{2q_e B}\,\boldsymbol b\times\nabla T_e .
\end{equation}
In linearizing these fluxes we vary \(B=|\boldsymbol B|\) and \(\boldsymbol b=\boldsymbol B/B\) as well. With \(\delta\) denoting the first variation and subscript \(0\) the equilibrium, the fluid equations are
\begin{equation}\label{eq:fluidapp}
\begin{aligned}
 &\partial_t\delta n_e+\nabla\cdot\delta\boldsymbol\Gamma_e=0,\\
 &q_e\big(\bhat\cdot\delta\boldsymbol E+
          \delta\boldsymbol b\cdot\boldsymbol E_0\big)
     =\delta\!\left(\frac{\boldsymbol b\cdot\nabla p_e}{n_e}\right),\\
 &(\partial_t+\boldsymbol v_{e0}\cdot\nabla)\delta T_e
   +\delta\boldsymbol v_e\cdot\nabla T_{e0}
   +\frac{2}{3}\,\delta\!\left(T_e\nabla\cdot\boldsymbol v_e
             +\frac{\nabla\cdot\boldsymbol Q_*}{n_e}\right)=0 .
\end{aligned}
\end{equation}
Continuity and Ampère's law use the same electron flux. Parallel force balance and the temperature equation close the system with \(\delta p_e=T_{e0}\delta n_e+n_{e0}\delta T_e\), where temperature is expressed in energy units. The angles are periodic. At a conducting flux surface \(\phi=\apar=0\) and \(\boldsymbol n\cdot\nabla\chi=0\). At a magnetic axis each scalar Fourier coefficient obeys the regularity condition for its angular index. We fix the constant scalar gauge where present.

\subsection{Ion moments for a tabulated distribution}\label{sec:numerical-f0}
To compute the perturbed charge and current from a table of \(F_{0s}\), we write its canonical moment in a form that requires only values of the distribution. The ion source \(\psi^*\rho_{s1}-\boldsymbol a^*\cdot\boldsymbol J_{s1}\) in the field equations contains a canonical moment of \(f_{1s}\) [Eq.~\eqref{eq:ionsources}]. Its weight \(W=H_{1s}[\psi,\boldsymbol a]\) is the perturbed Hamiltonian evaluated on the test potentials. For quasineutrality alone, \(W=q_s\psi\). With vanishing phase-space boundary flux, integration by parts gives
\begin{equation}\label{eq:weakmoment}
 \int W^*f_{1s}\dd\Lambda_s
   =\int W^*\{S_s,F_{0s}\}_{0s}\dd\Lambda_s
   =\int F_{0s}\{W^*,S_s\}_{0s}\dd\Lambda_s .
\end{equation}
A jump in a piecewise smooth \(F_{0s}\) contributes through its weak derivative. Integration by parts preserves that contribution and leaves derivatives only on the test weight \(W^*\) and the generating function \(S_s\). The direct term from the quadratic ion Hamiltonian is already weighted by \(F_{0s}\) [Eq.~\eqref{eq:ionsources}]. For distributions with finite moments, both integrals use \(F_{0s}\) interpolated on each species' five-dimensional \((\rho,\theta,\zeta,p_\parallel,\mu)\) grid, without smoothing to estimate a velocity derivative. The wave drives \(S_s\) coherently on resonant orbits. The weight \(\{W^*,S_s\}_{0s}\) generally lies outside the span of the density, flow and pressure weights, so fixing these four moments leaves the perturbed current undetermined.

A transport table held fixed in time can still vary along an unperturbed ion orbit. Applying \(D_{0s}\) to \(f_{1s}\) in Eq.~\eqref{eq:generator} and using the Jacobi identity gives
\begin{equation}\label{eq:frozen}
 D_{0s}f_{1s}+\{F_{0s},H_{1s}\}_{0s}=\{S_s,D_{0s}F_{0s}\}_{0s}.
\end{equation}
The right-hand side vanishes for a stationary kinetic equilibrium. For a frozen transport profile the term has the form obtained by displacing its sustaining source \(D_{0s}F_{0s}\) along with the ions. We prescribe this response for DIII-D by evolving \(S_s\) and applying Eq.~\eqref{eq:weakmoment} to the real table.

\subsection{Compatible states and the causal response}\label{sec:response}
A frequency alone does not tell us whether a mode will appear in a given field trace. To include the effect of the initial perturbation, we use the causal response of the coupled ion, electron and field equations. Let \(\HH\) be the Hilbert space of states satisfying the field constraints, boundary conditions and gauge of \secref{sec:physics}. Our well-posedness assumption is that the constrained equations admit a closed, densely defined generator \(G:D(G)\subset\HH\to\HH\) of a strongly continuous evolution \(S(t)\). For every compatible initial state the solution is
\begin{equation}\label{eq:evolution}
 U(t)=S(t)U_0,\qquad U_0\in\HH,\quad t\geq0 .
\end{equation}
The propagators form a semigroup, with \(S(0)=I\), \(S(t+\tau)=S(t)S(\tau)\) and \(S(t)V\to V\) as \(t\downarrow0\) for each \(V\in\HH\). The domain \(D(G)\) consists of states for which the initial time derivative \(GV=\lim_{h\downarrow0}[S(h)V-V]/h\) exists in \(\HH\). For such an initial state, \(\partial_t U=GU\).

The bound \(\|S(t)\|\leq M e^{bt}\) gives a half-plane on which we can obtain the response directly from the physical evolution,
\begin{equation}\label{eq:laplace}
 \Shat(z)U_0=\int_0^\infty e^{-zt}S(t)U_0\dd t
             =(zI-G)^{-1}U_0,\qquad \operatorname{Re}z>b .
\end{equation}
Indeed, integration by parts gives \(\Shat(z)(zI-G)V=V\) for \(V\in D(G)\). Conversely, applying \(S(h)\) to the integral shifts its lower time limit to \(h\) and introduces a factor \(e^{zh}\). Differentiating at \(h=0\) gives \((zI-G)\Shat(z)U_0=U_0\) for every \(U_0\in\HH\). The \emph{ordinary resolvent} \((zI-G)^{-1}\) continues the Laplace transform analytically as a bounded operator on \(\HH\) throughout the component of the resolvent set containing this half-plane.

Kinetic phase mixing can produce a regular oscillating density while finer scales develop in the ion distribution. To identify such an oscillation with a resonance we use a rigged Hilbert triple \(\TT\hookrightarrow\HH\hookrightarrow\TT^\times\), where \(\TT\) is a dense space of regular test states and \(\TT^\times\) its continuous antidual. Viewed as a map \(\TT\to\TT^\times\), the same response is assumed to admit a single-valued meromorphic continuation in \(z\) from the Laplace half-plane into the connected region of interest. We call this continuation the \emph{generalized resolvent} \cite{chiba}. At an isolated simple pole \(z_j=\gamma_j-\iu\omega_{r,j}\), let \(A_j:\TT\to\TT^\times\) be the residue. For \(U_0\in\TT\), the inverse Laplace transform along an upward vertical line \(\Gamma\) in \(\operatorname{Re}z>b\) is
\[
 U(t)=\frac{1}{2\pi\iu}\int_\Gamma e^{zt}\Shat(z)U_0\dd z .
\]
If \(\Gamma\) can be deformed to \(\Gamma'\) past finitely many such poles, the residue theorem gives
\begin{equation}\label{eq:physical}
 \begin{aligned}
 U(t) &= \sum_j e^{z_jt}\,A_jU_0 + U_{\mathrm{rem}}(t;U_0),\\
 U_{\mathrm{rem}}(t;U_0) &= \frac{1}{2\pi\iu}\int_{\Gamma'} e^{zt}\Shat(z)U_0\dd z .
 \end{aligned}
\end{equation}
At each simple pole the system fixes the signed frequency \(f_j=\omega_{r,j}/(2\pi)\), the amplitude growth rate \(\gamma_j\) and the residue \(A_j\), whose image \(A_j(\TT)\) is the space of possible mode structures. The initial state selects the response \(A_jU_0\), which can vanish. For a rank-one residue this choice sets only the complex amplitude of a fixed structure, while a higher rank also allows the spatial profile to vary. The remainder depends on both \(U_0\) and the deformed contour \(\Gamma'\) and includes the continuous-spectrum response left on that contour.

To determine when a residue gives a physical eigenmode, assume also that the adjoint \(S(t)^*\) preserves \(\TT\) and acts continuously there, so \(S(t)\) extends by duality to \(S(t)^\times\) on \(\TT^\times\). In the time shift of Eq.~\eqref{eq:laplace}, the integral over the omitted finite interval is entire in \(z\). Taking the residue at \(z_j\) therefore gives \(S(t)^\times A_j=e^{z_jt}A_j\). Every nonzero \(V\in A_j(\TT)\cap\HH\) thus satisfies \(S(t)V=e^{z_jt}V\) and evolves independently as an eigenmode of the original equations.

A resonant quasimode can have regular density and potential even when its full ion perturbation is a generalized state. For an initial perturbation exciting such a direction, Eq.~\eqref{eq:physical} gives
\[
 e^{z_jt}A_jU_0\in\TT^\times\setminus\HH,\qquad
 \sum_{\ell}e^{z_\ell t}A_\ell U_0+U_{\mathrm{rem}}(t;U_0)
      = S(t)U_0\in\HH .
\]
If the finite pole sum lies outside \(\HH\), the contour remainder also lies in \(\TT^\times\setminus\HH\) and supplies the cancellation that makes their sum a compatible state. A direct shift-invert calculation on the original equations seeks a nonzero eigenvector in \(\HH\). When \(A_j(\TT)\cap\HH=\{0\}\), no choice of shift yields a physical eigenvector representing that resonance. In \secref{sec:cylinder} we test this distinction against the ion-acoustic dispersion relation.

%% file: sections/transformation.tex
\section{From the continuous plasma response to a discrete auxiliary evolution}\label{sec:method}

\subsection{Constructing the auxiliary evolution}\label{sec:cayley}
Consider a contribution \(e^{z_jt}A_jU_0\) to the physical response of \secref{sec:response}. We want its counterpart at step \(k\) to be \(w_j^k A_jU_0\). The modulus of \(w_j\) would then set the gain per step and its argument the phase advance, while \(A_jU_0\) would still specify the amplitude and spatial structure excited by the physical initial state. We first construct a step operator for a chosen frequency map, then compare the two response functions to establish this correspondence for isolated simple poles. Guo and Zwart \cite[Lemma~4.1]{guozwart} used the resolvent identity for the classical Cayley map to relate bounds on continuous and discrete evolution.

Each auxiliary step requires a bounded inverse \((sI-G)^{-1}\) on the space of compatible states \(\HH\). We choose \(s\) in the component of the ordinary resolvent set reached from the Laplace half-plane (\secref{sec:response}). The second parameter, \(s_0\ne s\), is the physical spectral coordinate mapped to zero gain. These two points define the generalized Cayley map up to a common factor \(\kappa\) \cite{romangene,slepc},
\begin{equation}\label{eq:map}
 w(z)=\kappa\frac{z-s_0}{z-s},\qquad \kappa=g e^{\iu\vartheta},\quad g>0 .
\end{equation}
We seek a step that uses one application of the ordinary resolvent at \(s\). A linear combination of the current state and its response at \(s\) has the form \(P=\alpha I+\beta\Shat(s)\). Requiring \(\alpha+\beta/(s-z)=w(z)\) as a rational identity fixes both coefficients, \(\alpha=\kappa\) and \(\beta=\kappa(s_0-s)\). Thus the auxiliary evolution on the continuous state space is
\begin{equation}\label{eq:recurrence}
 \Uk_0=U_0,\qquad \Uk_{k+1}=P\Uk_k,\qquad
 P=\kappa\bigl[I+(s_0-s)\Shat(s)\bigr].
\end{equation}
The index \(k\) counts applications of this bounded operator, so an auxiliary step need not represent an interval of physical time. The spatial and velocity variables remain continuous. Changing \(s_0\) changes the scalar coefficient of the same solve. Gavrilyuk and Khoromskij \cite{gavrilyuk2011} used a Cayley step of this form to generate the coefficients of a Laguerre expansion of the wave function in Schrödinger evolution.

To determine what the step preserves, we sum the sequence from its initial state. We denote the resulting discrete response by \(\widehat S_{\mathrm C}\), with the subscript identifying the Cayley step in Eq.~\eqref{eq:recurrence}. Its one-sided Z transform and its inverse are
\[
 \widehat S_{\mathrm C}(w)U_0=\sum_{k=0}^\infty w^{-k-1}\Uk_k=(wI-P)^{-1}U_0,
 \qquad
 \Uk_k=\frac{1}{2\pi\iu}\oint_C w^k\widehat S_{\mathrm C}(w)U_0\dd w ,
\]
where the series converges for \(|w|>\|P\|\) and \(C\) is a positively oriented circle in that region enclosing the spectrum. For \(U_0\in\TT\), suppose deforming \(C\) to a closed contour \(C'\) crosses finitely many isolated simple poles \(w_j\) of the continued auxiliary response, with residues \(\widetilde A_j\). Then
\begin{equation}\label{eq:artificialresponse}
 \begin{aligned}
 \Uk_k &= \sum_j w_j^k\widetilde A_j U_0 + \Uk_{\mathrm{rem}}(k;U_0),\\
 \Uk_{\mathrm{rem}}(k;U_0) &= \frac{1}{2\pi\iu}\oint_{C'} w^k\widehat S_{\mathrm C}(w)U_0\dd w .
 \end{aligned}
\end{equation}
To identify these poles and residues, invert Eq.~\eqref{eq:map}. For \(w\ne\kappa\),
\[
 z(w)=s+\frac{\kappa(s-s_0)}{w-\kappa},\qquad
 wI-P=(w-\kappa)\,[z(w)I-G]\,(sI-G)^{-1}.
\]
Where both ordinary resolvents exist, inversion of the factors gives
\begin{equation}\label{eq:residue}
 \widehat S_{\mathrm C}(w)=\frac{I}{w-\kappa}+z'(w)\Shat(z(w)),\qquad
 z'(w)=\frac{s-z(w)}{w-\kappa}.
\end{equation}
Equality on the common open set gives the continuation of \(\widehat S_{\mathrm C}:\TT\to\TT^\times\) wherever the physical continuation in \secref{sec:response} is defined at \(z(w)\). Near a finite simple pole \(z_j\), the singular term of \(\Shat\) is \(A_j/(z-z_j)\). The derivative in Eq.~\eqref{eq:residue} cancels the local change of variable, giving
\[
 w_j=w(z_j),\qquad \widetilde A_j=A_j .
\]
This correspondence is one-to-one for isolated simple poles on the mapped continuation domain away from \(w=\kappa\). The complex spatial amplitude \(A_jU_0\) therefore accompanies both \(e^{z_jt}\) in physical time and \(w_j^k\) in the auxiliary steps, even for a quasimode with \(A_jU_0\in\TT^\times\setminus\HH\). Changing \(s_0\) changes the subsequent factor \(w_j^k\). A pole with \(A_jU_0=0\) remains absent. For \(s=1\), \(s_0=-1\) in dimensionless units, Eq.~\eqref{eq:residue} recovers Guo and Zwart's Eq.~(49) at \(\kappa=-1\) \cite{guozwart} and the vector identity of Ref.~\cite[proof of Theorem~2.1]{kerchy1997} at \(\kappa=1\). Uetake \cite[Lemma~4.3]{uetake} traced poles of equal order between continuous and discrete scattering resolvents.

The exceptional point \(w=\kappa\) is the image of \(z=\infty\). For a single finite mode \(\lambda\), the second term of Eq.~\eqref{eq:residue} equals
\[
 \frac{z'(w)}{z(w)-\lambda}
   =\frac{1}{w-w(\lambda)}-\frac{1}{w-\kappa}.
\]
Thus extracting a residue from the first term alone would introduce a spurious mode. For an unbounded, densely defined \(G\), the operator \(\kappa I-P=\kappa(s-s_0)\Shat(s)\) is injective with dense range \(D(G)\subsetneq\HH\). Hence \(\kappa\) belongs to the continuous spectrum of \(P\) on \(\HH\). The behaviour of the continued response there depends on its large-\(z\) behaviour. For example, poles tending to infinity can accumulate at \(\kappa\) after mapping. Equation~\eqref{eq:artificialresponse} extracts only the finite resonances crossed by the contour and leaves \(\kappa\) inside the remaining contour.

Eisner and Zwart relate polynomial semigroup growth to bounds on powers of the classical Cayley transform, with a converse estimate for analytic semigroups \cite{cogenerator}. Laguerre expansions represent continuous trajectories by a sequence of coefficients \cite{cayleylaguerre}. Kramer and Gorodetsky used a bilinear transform to generate discrete Markov parameters for a mechanical system \cite{kramer}. For a finite matrix, Schipp and Soumelidis \cite{schipp2012} showed how to select a subdominant eigenvalue by changing its relative weight in successive Laguerre--Fourier coefficients. For a fixed shift and starting vector, our first \(m\) states span the same rational Krylov space as \(U_0,\Shat(s)U_0,\ldots,\Shat(s)^{m-1}U_0\), since the step operator in Eq.~\eqref{eq:recurrence} is an affine function of \(\Shat(s)\). Changing the zero changes the weight \(w_j^k\) of each excited amplitude \(A_jU_0\) within that same space. Earlier spectral deformations of the Vlasov--Poisson system act on velocity \cite{crawford,hislop}. Here the response is continued in the Laplace variable \(z\), while the ion distribution enters Eq.~\eqref{eq:weakmoment} at real momenta throughout.

\subsection{Frequency selection and step count}\label{sec:selection}
When the initial perturbation excites both the target and a competing mode, each auxiliary step multiplies their amplitude ratio by \(r=|w(z_t)/w(z_c)|\). Modes with different phase advances can also be distinguished by fitting the complex field sequence (\secref{sec:solver}). The gain ratio measures how rapidly one contribution emerges above the other. For \(r>1\), a \(Q\)-fold increase in the target-to-competitor amplitude ratio requires \(\lceil\log Q/\log r\rceil\) steps. The common factor \(\kappa=g e^{\iu\vartheta}\) cancels in the ratio. We usually take \(g=1\), \(\vartheta=0\), as in both rows of Fig.~\ref{fig:map}. Each pole's gain then equals the ratio of its distances to the zero \(s_0\) and the solve point \(s\).

For the calculations below we use right-half-plane solve points \(s=a-\iu\omega_c\), \(a>0\). Reflecting \(s\) across the imaginary axis gives \(s_0=-\overline{s}=-a-\iu\omega_c\). With this choice, the gain is symmetric about \(f_c=\omega_c/(2\pi)\), with width parameter \(\Delta f=a/(2\pi)\). For growth rate \(\gamma\) and detuning \(\delta\omega=\omega_r-\omega_c\), the squared gain relative to neutral streaming is
\begin{equation}\label{eq:gain}
 \frac{|w(z)|^2}{g^2}=1+\frac{4a\gamma}{(a-\gamma)^2+\delta\omega^2}.
\end{equation}
The neutral line maps to \(|w|=g\), so this choice gives every growing pole greater gain than every damped pole. Choosing \(s_0\) independently of \(s\) can reverse this ordering (Fig.~\ref{fig:map}d). At \(f_c\pm\Delta f\), the phase of a neutral multiplier differs by a quarter turn from its value at the centre. For a growing mode with \(a\ne\gamma\), the excess squared gain \(|w|^2/g^2-1\) falls to half its peak at \(|f-f_c|=|a-\gamma|/(2\pi)\). The peak rises and narrows as \(a\) approaches \(\gamma\). With a known growth rate and frequency uncertainty \(\pm\epsilon_f\), \(a=\sqrt{\gamma^2+(2\pi\epsilon_f)^2}\) maximizes the gain at the worst detuning. A shift close to a physical eigenvalue can also make the solve more expensive.

For any \(s_0\ne s\), the locus \(|w(z)|=g\) in the physical plane is the perpendicular bisector of the segment joining \(s\) and \(s_0\). Even at unit common gain, the contribution from a physically damped mode grows at each auxiliary step if its pole lies closer to \(s\) than to \(s_0\). To give poles inside a chosen disk greater gain than those outside, specify a disk of centre \(c=\gamma_* -\iu\omega_*\) and radius \(R\) in units of \(\srate\), and choose a regular forward solve point \(s\) inside it with \(s\ne c\). Inverting \(s\) in the boundary circle fixes \(s_0\) and gives an exact gain threshold,
\begin{equation}\label{eq:targetdisk}
 s_0=c+\frac{R^2}{\overline{s-c}},\qquad
 |z-c|<R \quad\Longleftrightarrow\quad
 |w(z)|>g\,\frac{R}{|s-c|}\qquad(z\ne s).
\end{equation}
For a damped target the disk must have \(R>|\gamma_*|\) to reach the open right half-plane. We place the solve point on its horizontal diameter at \(s-c=[R+\max(0,-\gamma_*)]/2\), provided \(s\) is regular. A damped mode inside this disk has greater gain per step than any unstable mode outside it. Some neutral streaming frequencies can have still larger gains. For any damped pole \(|w(z_j)|\leq\sup_{\nu\in\mathbb R}|w(\iu\nu)|\) by the maximum-modulus principle, since \(w\) is bounded and analytic in the left half-plane. The summed field depends on which continuum frequencies are excited and on their relative phases, as the cylinder in \secref{sec:cylinder} illustrates.

At fixed \(s\), the ordering of the gains has a geometric limit. In the plane of \(\xi=(z-s)^{-1}\), Eq.~\eqref{eq:map} makes the gain proportional to the distance from \(\xi_0=(s_0-s)^{-1}\). The target can have a larger gain than every member of a finite set of competitors precisely when a disk encloses them and excludes the target, equivalently when the target lies outside their convex hull. If their convex hull has diameter \(D>0\) and the target is a distance \(d\) from it, the ratio of the target gain to the largest competing gain satisfies \(\lvert w(z_t)\rvert/\max_j\lvert w(z_j)\rvert\le 1+2d/D\), with \(j\) ranging over the competitors. Every enclosing disk has radius at least \(D/2\), and the target lies at most \(d\) beyond its rim. If the solve point is free, the gain of an isolated growing eigenvalue relative to any finite set of distinct competitors has no finite upper bound, since a regular \(s\) can approach that eigenvalue from the resolvent set.

For a physical time step \(h>0\), take \(s_0=-\overline s\), \(a=2/h\), \(\omega_c=0\), \(g=1\) and \(\vartheta=\pi\), giving \(\kappa=-1\). Equations~\eqref{eq:map} and~\eqref{eq:recurrence} give the multiplier and update of physical-time Crank--Nicolson (CN) on its domain,
\[
 w_{\rm CN}(z)=\frac{1+hz/2}{1-hz/2},\qquad
 \frac{\Uk_{k+1}-\Uk_k}{h}=G\,\frac{\Uk_{k+1}+\Uk_k}{2}.
\]
Starting at \(\Uk_0=U(t)\) therefore gives \(\Uk_k=U_{\rm CN}(t+kh)\). For a mode \(Gv=zv\), this rational multiplier is the \([1/1]\) Padé approximant to the exact one-step factor \(e^{hz}\). To identify a pole we invert the fitted multiplier, \(z=2(w_{\rm CN}-1)/[h(w_{\rm CN}+1)]\), so \(h\) can be chosen for mode separation even when the numerical phase advance differs appreciably from \(-\omega_r h\). For an oscillatory growing mode \(z_t=\gamma-\iu\omega_r\), the CN gain relative to a neutral component is largest at \(h=2/|z_t|\). At this step size,
\[
 \max_{h>0}\log|w_{\rm CN}(z_t)|
 =\frac12\log\frac{|z_t|+\gamma}{|z_t|-\gamma}
 \simeq \frac{\gamma}{|\omega_r|}\qquad(\gamma\ll|\omega_r|).
\]
This small gain limits CN at weak drive. With \(s_0=-\overline{s}\) and the target at the band centre, choosing \(a=b\gamma\) with \(b>1\) gives the shifted gain \(|w(z_t)|/g=(b+1)/(b-1)\), independent of the target frequency. For \(b=1.25\) the gain is nine at the centre and falls to 2.39 when the frequency estimate misses by one growth rate, \(|\omega_r-\omega_c|=\gamma\). The number of steps needed to resolve the target in the field signal also depends on the initial amplitudes and phases of the excited modes and on the continuum contribution.

\subsection{Computing the response and recovering its modes}\label{sec:solver}
We evaluate the physical equations at \(s\) before discretizing. At step \(k\) we solve for \(V_k=\Shat(s)\Uk_k\) and update \(\Uk_{k+1}=\kappa[\Uk_k+(s_0-s)V_k]\). On a finite velocity mesh the mapped discrete spectrum governs the calculation. Over successive auxiliary steps the computed field can reproduce the signal of a continuum quasimode (\secref{sec:cylinder}) before recurrence on the velocity grid. Fields and ion generating functions use the same Fourier convention, \(\exp[\iu(m\theta-n\zeta)]\), and can retain different ranges of poloidal harmonics. Cubic splines span the radial and parallel-momentum coordinates on nonuniform meshes, and each species has its own velocity grid. For each scalar field harmonic we enrich the fractional electron density on every radial cell away from the magnetic axis with the function \(16t^2(1-t)^2\), where \(t\in[0,1]\) measures distance across the cell. Its value and first derivative vanish at both ends. The cell containing a collapsed magnetic axis retains the regular scalar basis.

Conservation of magnetic moment separates the ion coefficients of \(V_k\) into blocks \(x_\alpha\), one per species and \(\mu\) node. They couple through the field and electron-fluid coefficients \(y\). The forcing \(C_\alpha y\) drives each ion generator and \(D_\alpha x_\alpha\) deposits its charge and current. With the direct ion and electron-fluid terms in \(F\), the equations at \(s\) read \(T_\alpha x_\alpha=b_\alpha+C_\alpha y\) and \(Fy+\sum_\alpha D_\alpha x_\alpha=b_y\). The loads \(b_\alpha,b_y\) come from applying the mass operator to \(\Uk_k\). Eliminating the ions gives
\begin{equation}\label{eq:schur}
 \begin{aligned}
 \left(F+\sum_\alpha D_\alpha T_\alpha^{-1}C_\alpha\right)y
     &= b_y-\sum_\alpha D_\alpha T_\alpha^{-1}b_\alpha,\\
 x_\alpha&=T_\alpha^{-1}b_\alpha+T_\alpha^{-1}C_\alpha y .
 \end{aligned}
\end{equation}
At fixed position and \(\mu\), the Jacobian-weighted drive \(d_sH_{1s}\) is at most quadratic in \(p_\parallel\) [Eq.~\eqref{eq:h1app}], so the weights \(1,p_\parallel,p_\parallel^2\) represent the field drive \(C_\alpha y\) exactly. In the reverse coupling, the full tabulated \(F_{0s}\) weights the orbit-dependent charge and current in \(D_\alpha x_\alpha\) [Eq.~\eqref{eq:weakmoment}]. Two ion populations with the same equilibrium density, flow and pressures can therefore contribute differently at resonance.

At fixed equilibrium, grid and solve point \(s\), changing the zero \(s_0\) changes the relative mode gains while reusing every ion factorization. For the NUBEAM calculation of the DIII-D BAEs in \secref{sec:d3d}, 52 ion blocks couple through 3,946 field and electron unknowns out of 2.54 million coefficients. We factor the blocks in parallel, precondition the field problem with a low-order momentum projection, and store the ion response to each accepted field direction for subsequent steps and initial states. Each new load \(b_\alpha\) requires a solve with the existing factorization. We check the recovered field and ion state in the original equations.

We fit the same multipliers to all initial states while allowing each state its own complex field amplitudes. For a window beginning at step \(k_0\), we collect the field coefficients from all initial states into a matrix \(Y\), dividing row \(\ell\) by \(g^\ell\) and using separate root-mean-square scales for the scalar and vector potentials. For \(M\) common multipliers set \(D_{\ell j}=(w_j/g)^\ell\), with \(\ell=0\) at the start of the window. Variable projection \cite{golub} determines both,
\begin{equation}\label{eq:fit}
 \min_{w_1,\ldots,w_M}\big\|(I-DD^+)Y\big\|_{\mathrm F}^2,\qquad C=D^+Y,
\end{equation}
where \(D^+\) is the pseudoinverse. For \(M\) excited modes with distinct multipliers and linearly independent field profiles, \(M+1\) exact consecutive snapshots determine the one-step map on their span. A matrix pencil initializes the fit and the Bayesian information criterion ranks the candidate orders. Inverting Eq.~\eqref{eq:map} gives the physical frequencies and growth rates. On the subspace of consistent finite dynamics, a regular solve gives an invertible \(\kappa I-P\). In the full descriptor system, infinite generalized eigenvalues map to \(w=\kappa\). The code rejects a fitted multiplier equal to \(\kappa\) and reports \(|z'(w)|=|\kappa(s-s_0)|/|w-\kappa|^2\), the local amplification of multiplier error, for nearby fits. Restoring field units in row \(j\) of \(C\) gives an estimate of the field components of \(w_j^{k_0}A_jU_0\) for each initial state.

We identify a mode across windows or equilibria by comparing the complex fields. For \(u=(\phi,\apar)\) and \(v\), with fixed channel scales \(s_h\) and physical volume element \(\dd V\), we use
\begin{equation}\label{eq:overlap}
 {\cal O}(u,v)=\frac{|\langle u,v\rangle_V|}{\|u\|_V\,\|v\|_V},\qquad
 \langle u,v\rangle_V=\sum_h\int\frac{u_h^*v_h}{s_h^2}\dd V .
\end{equation}
In the DIII-D comparisons each potential uses its reference volume norm as the scale in both modes. One complex factor aligns the two potentials and preserves their relative phase. Predicting later samples from an earlier fit checks whether the inferred poles account for the subsequent evolution.

%% file: sections/itpa.tex
\subsection{Mode selection and cost in the ITPA Alfvén benchmark}\label{sec:itpa}

\begin{figure}[!htbp]
 \centering\includegraphics[width=\linewidth]{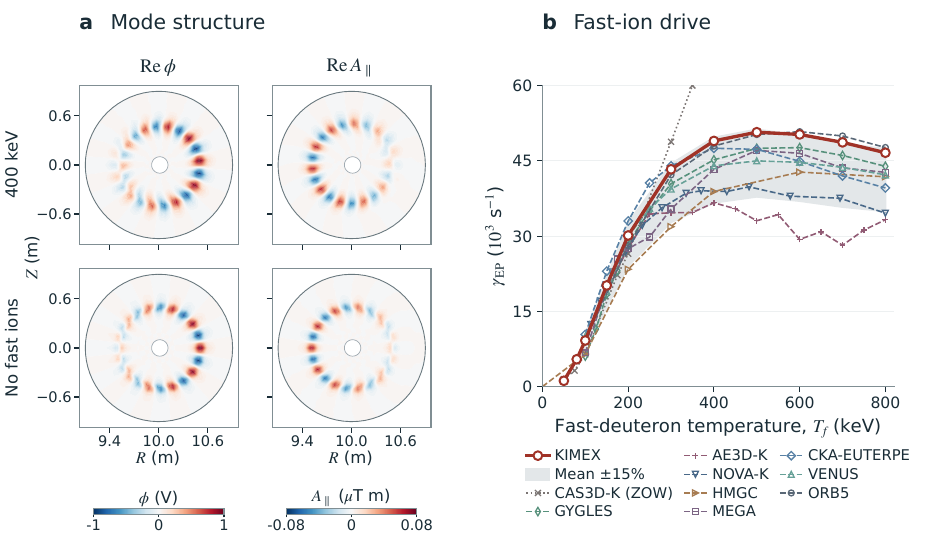}
 \caption{ITPA toroidicity-induced Alfvén eigenmode. (a) Real electrostatic and parallel vector potentials at 400~keV (top) and without fast ions (bottom). In each row a common complex factor sets \(\phi=1\)~V at its largest modulus. (b) Fast-ion drive from KIMEX (open red circles) and the published benchmark \cite{itpa}. Dashed curves use the zero-Larmor-radius approximation and the dotted CAS3D-K curve uses zero orbit width. The shaded mean \(\pm15\%\) band covers 100--800~keV.}
 \label{fig:itpa}
\end{figure}

In the ITPA benchmark \cite{itpa}, varying the fast-deuteron temperature at fixed density takes the same \(|n|=6\) TAE from weak to strong drive. We compare how long physical and artificial evolution take to resolve its frequency and growth rate at the same accuracy. At weak drive the field oscillates through many periods before the growing mode separates from the Alfvén continuum. We impose conducting boundaries at \(\rho=0.10\) and 0.90. The dominant \(|m|=10,11\) harmonics couple near \(r/a=0.50\). At 400~keV the mode in Fig.~\ref{fig:itpa}a has frequency 67.5~kHz and net growth rate \(4.90\times10^4~\srate\). With the fast ions removed, its radial localization agrees with CKA \cite{itpa}. Subtracting the zero-fast-ion rate on each mesh changes the drive by less than \(0.01\%\) even at 50~keV. The fast-ion drive rises from \(1.16\times10^3~\srate\) at 50~keV to \(50.71\times10^3~\srate\) at 500~keV, then falls by 8\% at 800~keV. From 100 to 800~keV, seven of the nine points fall within the published band in Fig.~\ref{fig:itpa}b. The 600 and 700~keV values exceed its upper edge by \(0.18\times10^3\) and \(0.20\times10^3~\srate\), respectively.

At 50~keV the TAE completes 56 oscillations at 64.9~kHz in one growth time. Even the optimal CN step therefore amplifies it by only a factor of 1.0029 relative to a neutral wave (\secref{sec:selection}). A shift centred on the prior frequency with \(a=1.30\gamma_{\rm prior}\) gives a factor of 7.42. Fits to the shifted \(|m|=10,11\) harmonics of the electrostatic potential give a growth rate of \(+1.16\times10^3~\srate\) with one, two or three exponentials.

The shear Alfvén continuum can obscure even the sign of this weak growth. A separate shift estimates the complex TAE amplitude excited by the common initial state. To isolate the continuum contribution, we evolve the ideal shear waves on each flux surface of the same equilibrium with amplitudes fixed by the initial residual in \(\phi\) and \(\apar\). Each continuum wave has unit multiplier modulus under both maps, yet a two-exponential fit to their superposition over steps 0--8 places a frequency inside the 62.34--70.64~kHz gap. After we add the measured TAE to this reconstructed continuum, the fit to the combined CN signal puts one component 38.3~Hz from the TAE frequency. Its gain per step is 0.960, compared with 1.003 for the TAE alone. The resulting growth-rate estimates for the combined signal are \(-16\,853~\srate\) under CN and \(+1161~\srate\) under the shift. In the coupled drift-kinetic simulation, subtracting the predicted continuum signal from the same two CN harmonics changes their eight-step, single-exponential estimate from \(-12\,766\) to \(+1352~\srate\).

Table~\ref{tab:itpa-cost} compares two ways of resolving the TAE from the same broadband perturbation on the same mesh. At each temperature both methods receive the same frequency and growth estimates. For example, at 50~keV both use 64.930~kHz and \(+1172~\srate\) from an earlier 56-step broadband calculation. We select the CN step or Cayley shift and the readout windows separately for each method. In each of two cold runs, both staggered windows must recover the real frequency and net growth to within \(1\%\) of the independent reference, with volume-weighted overlaps of at least 0.98 separately for \(\phi\) and \(\apar\). In the separate temperature scan for Fig.~\ref{fig:itpa}, both windows pass at all eleven temperatures. The minimum overlaps across these 22 windows are 0.999994 for both potentials.

\begin{table}[!htb]
\centering\small
\caption{ITPA mode on one performance core of an Intel Core Ultra 7 265K. Later-window errors \(\epsilon_x=100(x-x_{\rm ref})/x_{\rm ref}\) use independent 24--40-step Cayley references on each grid before rounding. Entries marked \({<}0.5\) indicate an absolute relative error below \(0.5\%\). Each reported method passed both windows in both cold repeats, including separate volume-weighted shape overlaps of at least 0.98 for \(\phi\) and \(A_\parallel\). Times and later-window errors are means of the repeats. With the common estimates supplied, wall times include input loading, matrix assembly and factorization, evolution, mode extraction and verification.}
\label{tab:itpa-cost}
\begingroup\small
\setlength{\tabcolsep}{2pt}
\begin{tabular*}{\linewidth}{@{\extracolsep{\fill}}*{12}{c}@{}}
\toprule
\(T_f\) & \multicolumn{2}{c}{Cayley reference} & \multicolumn{4}{c}{Physical-time CN} & \multicolumn{4}{c}{Shifted Cayley} & Speedup \\
\cmidrule(lr){2-3}\cmidrule(lr){4-7}\cmidrule(lr){8-11}
(keV) & \(f\) (kHz) & \(\gamma_{\rm net}\) (\(10^3\,\mathrm{s}^{-1}\)) & \(\epsilon_f\) (\%) & \(\epsilon_\gamma\) (\%) & Steps & Time (s) & \(\epsilon_f\) (\%) & \(\epsilon_\gamma\) (\%) & Steps & Time (s) & \(\times\) \\
\midrule
50 & 64.9 & 1.17 & \({<}0.5\) & \({<}0.5\) & 1024 & 2401.0 & \({<}0.5\) & \({<}0.5\) & 8 & 113.1 & 21.2 \\
80 & 64.2 & 5.45 & \({<}0.5\) & \({<}0.5\) & 224 & 600.2 & \({<}0.5\) & \({<}0.5\) & 8 & 112.7 & 5.3 \\
100 & 63.9 & 9.19 & \({<}0.5\) & \(+0.73\) & 144 & 431.6 & \({<}0.5\) & \({<}0.5\) & 8 & 108.7 & 4.0 \\
150 & 63.5 & 20.2 & \({<}0.5\) & \(-0.56\) & 80 & 261.8 & \({<}0.5\) & \({<}0.5\) & 8 & 103.3 & 2.5 \\
200 & 63.9 & 30.1 & \({<}0.5\) & \({<}0.5\) & 32 & 153.7 & \({<}0.5\) & \({<}0.5\) & 8 & 101.0 & 1.5 \\
300 & 65.7 & 43.3 & \({<}0.5\) & \({<}0.5\) & 32 & 76.7 & \({<}0.5\) & \({<}0.5\) & 5 & 42.6 & 1.8 \\
400 & 67.5 & 49.0 & \({<}0.5\) & \({<}0.5\) & 32 & 78.4 & \({<}0.5\) & \({<}0.5\) & 5 & 43.9 & 1.8 \\
500 & 69.1 & 50.7 & \({<}0.5\) & \({<}0.5\) & 32 & 80.0 & \({<}0.5\) & \({<}0.5\) & 5 & 44.2 & 1.8 \\
600 & 70.3 & 50.3 & \({<}0.5\) & \({<}0.5\) & 40 & 92.1 & \({<}0.5\) & \({<}0.5\) & 5 & 45.1 & 2.0 \\
700 & 71.3 & 48.7 & \({<}0.5\) & \(+0.76\) & 32 & 84.5 & \({<}0.5\) & \({<}0.5\) & 5 & 44.8 & 1.9 \\
800 & 72.1 & 46.6 & \({<}0.5\) & \({<}0.5\) & 36 & 120.5 & \({<}0.5\) & \({<}0.5\) & 5 & 68.6 & 1.8 \\
\bottomrule
\end{tabular*}
\endgroup
\end{table}

At 50~keV the physical-time CN and shifted calculations meet the same tolerance in 1024 and eight steps, respectively. This 128-fold reduction in steps gives a 21.2-fold reduction in wall time (2401 versus 113~s), since both runs also load the inputs, assemble and factor the system, and extract and verify the mode. Across the eleven temperatures the measured speedup ranges from 1.5 to 21.2. As the physical drive increases, the largest possible CN amplitude gain relative to a neutral wave rises from \(0.29\%\) per step at 50~keV to \(2.31\%\) at 100~keV and \(7.78\%\)--\(12.37\%\) at 200--800~keV. The tuned CN steps attain at least 97\% of the maximum logarithmic gain at each temperature.

%% file: sections/cylinder.tex
\subsection{Selecting a damped ion-acoustic resonance in the presence of two instabilities}\label{sec:cylinder}

Three proton streams in a uniform magnetized cylinder support two ion-acoustic waves with growth rates of \(+26\,269\) and \(+21\,520~\srate\). We target the second least-damped acoustic resonance in the density response, in competition with both growing waves and the least-damped resonance. For either initial perturbation, contour projection onto the discrete spectral subspaces around the faster and slower growing branches gives density norms of \(2.6\%\) and \(6.2\%\) of the initial density norm, respectively. The three streams are drifting Gaussians, which we tabulate on the real momentum grid for the initial-value calculation. Their analytic form gives an independent reference through the long-wavelength dispersion relation
\begin{equation}\label{eq:sound}
 \frac{T_i}{(5/3)T_e}
 +\sum_b\frac{\eta_b}{s_b^2}\big[1+\xi_b Z(\xi_b)\big]=0,\qquad
 \xi_b=\frac{\omega/(k_\parallel v_{ti})-u_b}{\sqrt{2}\,s_b},\qquad
 \omega=2\pi f+\iu\gamma .
\end{equation}
The triples (density fraction, drift, velocity spread) are \((0.24,-1.824,0.43)\), \((0.48,-0.124,0.44)\) and \((0.28,1.776,0.63)\), with reference ion temperature \(T_i=100~\mathrm{eV}\), \(T_e=240~\mathrm{eV}\) and \(k_\parallel=1~\mathrm{m}^{-1}\). Velocities are in units of \(v_{ti}=\sqrt{T_i/m_p}\).

Continuing the plasma dispersion function \(Z\) from \(\operatorname{Im}\xi>0\) \cite{friedconte} gives the target at \(54.325\)~kHz with \(\gamma=-20\,852~\srate\). At this root the left-hand side of Eq.~\eqref{eq:sound}, evaluated with the ordinary real-velocity integral for \(Z\), is \(0.09134-0.08962\iu\). The Landau contour passing below the resonant velocity gives zero. Thus the damped oscillation is a pole of the continued acoustic response, with no ordinary acoustic eigenmode at that frequency in the long-wavelength model. A contour count on the original discrete equations finds no eigenvalue within \(0.2|\gamma_j|\) of \(z_j\).

We target the resonance using estimates of \(55\)~kHz and \(-20\,000~\srate\) and keep the same selection parameters throughout the damping study. At fixed solve point \(s\), moving the zero from \(s_0=-\overline{s}\) to its tuned value raises the target's gain per step from 0.73 to 2.99. The two growing waves then have gains of 1.31 and 1.81. In the computed density signal, the ratio of successive radial norms approaches the gain of the damped resonance (Fig.~\ref{fig:sound}a).

\noindent\begin{minipage}{\linewidth}\captionsetup{type=figure}
 \centering\includegraphics[width=\linewidth]{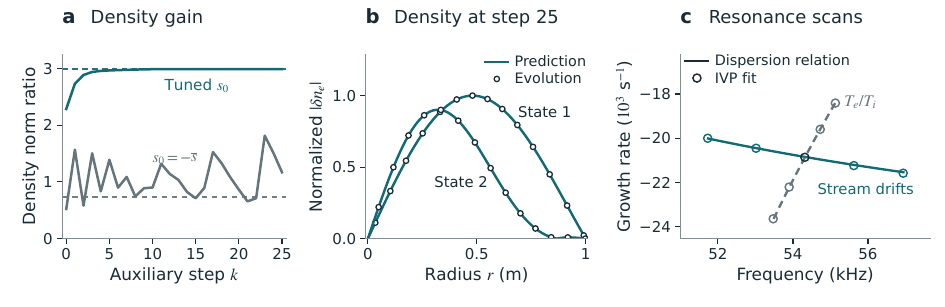}
 \caption{Selection of the damped resonance on the 512-cell momentum grid. (a) For initial state 1, solid curves give the ratio of successive radial density norms and dashed lines give the gain of the target dispersion root for the two choices of \(s_0\). Both use 55~kHz and \(\operatorname{Re}s=1.3333\times10^5~\srate\); the tuned zero has \(\operatorname{Re}s_0=4.4\times10^5~\srate\) at the same frequency. The tuned zero gives the damped target a gain of 2.99 per step, compared with 1.31 and 1.81 for the two unstable waves. (b) A single exponential fitted to steps 12--19 for each initial state predicts its electron density at step 25. Both profiles use the predicted peak for state 1 as their common normalization. (c) The lines trace the dispersion root of Eq.~\eqref{eq:sound} as the three stream drifts (solid) or \(T_e/T_i\) (dashed) vary. Open circles give the frequencies and growth rates fitted to the density from initial state 1. The parameter increases from left to right in steps of \(5\%\) of its central value.}
 \label{fig:sound}
\end{minipage}\par\medskip

Changing the initial perturbation shifts the density peak inward with less than \(1\)~Hz change in frequency (Fig.~\ref{fig:sound}b), as the parallel dispersion relation leaves the radial envelope free at this order. For each initial state we fit a single complex multiplier to adjacent radial density profiles at steps 12--19, weighting each squared residual by the inverse squared norm of the earlier profile. With this multiplier fixed, we fit the complex radial amplitude using the same inverse-norm weighting across all eight profiles. The first perturbation gives \(54.316\)~kHz and \(\gamma=-20\,867~\srate\). Across both states and both momentum meshes, the relative \(L^2\) error of the predicted complex density over steps 21--25 is below \(0.13\%\). With the reflected zero the prediction error exceeds \(46\%\) for both states on the 512-cell mesh.

Starting from this equilibrium, we vary the magnitude of all three drifts together or vary \(T_e/T_i\) at fixed \(T_i\), each by up to \(10\%\). Increasing the drift separation raises the frequency and strengthens the damping. Raising the electron temperature also raises the frequency but weakens the damping (Fig.~\ref{fig:sound}c). With the same selection parameters and fitting window, the damped oscillation remains identifiable at all nine equilibria for both realizations of \(1\%\) node noise across the velocity grid at fixed density, flow and pressure. At the central equilibrium, increasing the noise to \(10\%\) leaves the fitted frequencies within \(1.62\%\) of the unperturbed dispersion frequency, while the inferred damping rates differ from the unperturbed rate by up to \(14\%\). For the two realizations, the relative errors in the five withheld density profiles at the central equilibrium rise from \(2.05\%\) and \(2.18\%\) at \(1\%\) noise to \(23.49\%\) and \(15.95\%\) at \(10\%\) noise.

At the central equilibrium a separate transform selects the weaker growing wave. Extrapolated to step zero, the fitted complex density profiles differ from the physical contour projections by \(0.008\%\) and \(0.052\%\) in relative radial \(L^2\) norm for the two initial states, without rescaling or phase alignment. The first initial perturbation gives \(16.189\)~kHz and \(+21\,518~\srate\); the second gives \(+21\,517~\srate\). These agree with \(16.190\)~kHz and \(+21\,520~\srate\) from Eq.~\eqref{eq:sound}. The five-step density prediction error stays below \(0.032\%\) for both states on both meshes. This growing branch also permits an independent check using the real-velocity dispersion integral of each noisy table. At the central equilibrium, \(10\%\) node noise changes its dispersion-root growth rate from \(21\,520~\srate\) to \(20\,284\) and \(23\,473~\srate\) in the two realizations. The selected evolutions recover each noisy root to within \(0.31\)~Hz in frequency and \(2.8~\srate\) in growth rate.

%% file: sections/d3d.tex
\subsection{Fast-ion shape and competing modes in DIII-D}\label{sec:d3d}

The stability of beta-induced Alfvén eigenmodes in DIII-D depends on the neutral-beam injection geometry \cite{heidbrink}. On the 1200~ms equilibrium of discharge \#178631, we test whether the shape of the fast-ion distribution affects the growth of the inner and outer BAEs at fixed density, flow and pressures. We compare a TRANSP/NUBEAM distribution \(F_{\rm NB}\) with a bi-Maxwellian \(F_{\rm BM}\) matched locally in four moments,
\begin{equation}\label{eq:fourmoments}
 \int (F_{\rm BM}-F_{\rm NB})
 \begin{pmatrix} 1\\ v_\parallel\\ m_s(v_\parallel-u_\parallel)^2\\ \mu B_0 \end{pmatrix}
 \dd{\cal V}_s=\boldsymbol 0,\qquad v_\parallel=p_\parallel/m_s .
\end{equation}
Here \(u_\parallel\) is the common mean parallel velocity. The solver accepts \(F_0(\rho,\theta,\zeta,p_\parallel,\mu)\) directly. For a stationary axisymmetric equilibrium, a distribution specified in constants of motion can be tabulated on this same grid as
\[
 F_0=\mathcal F(E,\mu,P_\varphi),\qquad E=\frac{p_\parallel^2}{2m_s}+\mu B_0+q_s\phi_0,
 \qquad P_\varphi=(q_s\boldsymbol A_0+p_\parallel\bhat)\cdot\partial_\varphi\boldsymbol R .
\]
Here \(\varphi\) is the physical toroidal symmetry angle and the equilibrium vector potential is in an axisymmetric gauge. The expression for \(P_\varphi\) follows from the guiding-centre one-form in Appendix~\ref{app:theory}. For the transport input used here, the velocity-space shape comes from a 25~ms average centred at 1545~ms in the same discharge, with the fast-ion pressure normalized to the 1200~ms profile. We calculate the linear response about each frozen population as in Eq.~\eqref{eq:frozen}.

\begin{figure}[!htb]
 \centering\includegraphics[width=\linewidth]{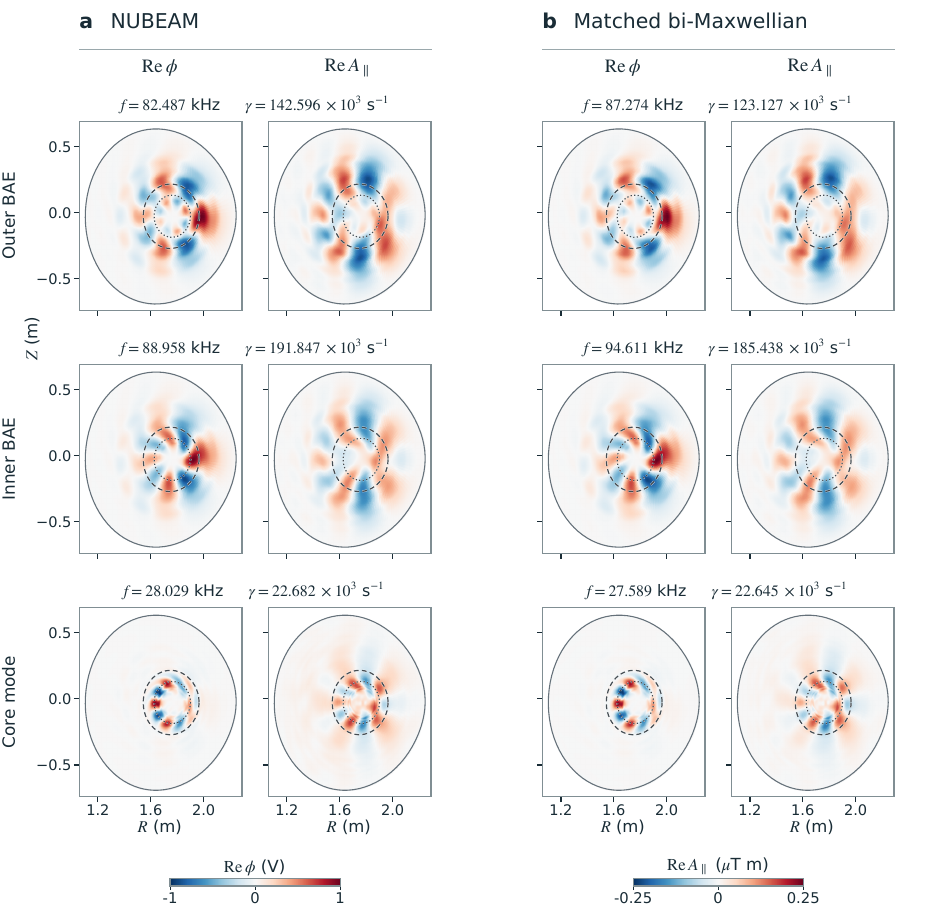}
 \caption{Electrostatic and parallel vector potentials of three \(n=3\) modes in DIII-D \#178631 with (a) the NUBEAM fast-deuteron distribution, filtered over 0.65 bin in energy and pitch and rescaled to the equilibrium fast-ion pressure, and (b) its matched bi-Maxwellian. The labels give the plasma-frame frequency and net growth rate. Dotted and dashed curves mark the inner and outer \(q=4/3\) surfaces. One complex factor per mode sets \(\max|\phi|=1\)~V. The NUBEAM phase makes \(\phi_4\) real and positive at its peak. The bi-Maxwellian phase aligns the two potentials jointly with their NUBEAM counterparts.}
 \label{fig:d3d-modes}
\end{figure}

For this discharge Choi et al.\ located an \(m=4,n=3\) BAE near the radius of the beta-induced accumulation point in the Alfvén continuum. The measured branch near 1215~ms had an inferred plasma-frame frequency of about 81~kHz \cite{choi2021}. For each distribution a shift to the high-frequency band resolves two branches (Fig.~\ref{fig:d3d-modes}). We identify them as BAEs from their frequency band, dominant \(m=4\) electrostatic and \(m=5\) parallel-vector-potential harmonics, and localization near the \(q=4/3\) surfaces. The outer BAE peaks beyond the outer surface and the inner BAE between the two. The outer and inner frequencies in the bi-Maxwellian runs of Fig.~\ref{fig:d3d-modes} exceed their NUBEAM counterparts by 4.79 and 5.65~kHz, respectively. The runs compared here also differ in velocity resolution and slightly in electron background. We use a common mesh and electron background below to isolate the effect of distribution shape on growth. At a fixed solve point, moving the zero increases the ratio of the two step gains (outer to inner) from 2.61 to 4.56. Using steps 3--8 to fit a single outer mode and leaving one intervening step, we predict five withheld two-potential fields. The largest single-step relative error across both initial perturbations falls from \(6.61\%\) with \(s_0=-\overline{s}\) to \(3.33\%\) with the tuned zero.

To distinguish the effect of bin-scale structure from that of the overall distribution shape, we take the unfiltered histogram as reference and compare all distributions on a common velocity mesh and electron background within each band. Replacing the unfiltered table by its matched bi-Maxwellian on these same meshes reduces the outer and inner BAE net growth rates by \(13.5\%\) and \(3.1\%\). A Gaussian filter of width 0.65 bin reduces the curvature of the distribution in the two velocity coordinates by 44--46\% inside the beam. Restoring the four moments keeps the rms change in the fast-ion pressure gradient to \(0.31\%\) in the mode region. With filtering alone at fixed moments, the outer and inner BAE growth rates rise by \(0.06\%\) and \(0.19\%\), respectively, and the largest frequency shift is \(0.16\%\). The matched populations differ, for example, in their high-energy tails. Ions above the last NUBEAM bin at 122.4~keV carry \(8.4\%\) of the bi-Maxwellian fast-ion scalar pressure in the mode region.

To test whether each BAE can still be selected in a noisy distribution, we first establish the result for the unfiltered histogram. We keep \(s\) fixed and choose \(s_0\) separately for each target. The target-to-competitor gain ratio is 3.94 for outer-branch selection and 2.42 for inner-branch selection. We repeat both runs on two tables formed by independently perturbing the energy--pitch bins by \(\pm10\%\) and restoring the four moments. For all three tables, single-mode fits to either initial perturbation recover the branch selected by \(s_0\). Using steps 14--20 for the fit, the maximum relative prediction errors over steps 21--25 are \(0.0211\%\) for \(\phi\) and \(0.0142\%\) for \(\apar\). Relative to the unfiltered case, the two perturbed tables shift the fitted frequencies by at most \(0.12\%\) and the growth rates by at most \(0.79\%\). The corresponding minimum overlaps with the unperturbed modes are 0.99995 for \(\phi\) and 0.99923 for \(\apar\).

At lower frequency a third mode peaks near the inner \(q=4/3\) surface. With the NUBEAM distribution the core mode grows at 0.118 times the rate of the inner BAE, so its amplitude relative to that BAE would fall by a factor of about 418 in one core-mode period of physical time. Each low-frequency auxiliary step instead increases the core-to-BAE amplitude ratio by a factor of about 5.4. The map with \(s_0=-\overline{s}\) centred at 27.8~kHz with common gain \(g=0.30\) gives the core a gain of 1.74 and either BAE a gain of 0.32. Starting from the prepared compatible perturbations, the high- and low-frequency solver runs together take 10.9~min for NUBEAM and 7.3~min for the bi-Maxwellian. Each run uses 32 physical cores on one node with a 125~GiB memory allocation.

Grid refinement affects the core growth rate more strongly than the BAE growth rates. The BAE frequencies and growth rates for both distributions in Fig.~\ref{fig:d3d-modes} agree with a refined grid to within \(0.52\%\) and \(0.75\%\), respectively, relative to the refined values. Across both branches, both distributions, both windows and both initial perturbations, the smallest overlaps are 0.9988 for \(\phi\) and 0.9493 for \(\apar\). With the plotted NUBEAM table and electron background fixed, refining the fast-ion velocity mesh raises the core frequency from 28.029 to 28.117~kHz and lowers growth by \(2.16\%\). With a wider poloidal basis the first NUBEAM fit recovers a similar core potential profile, but the branch assignment changes across fitting windows. In the separate smoothing test we match the 0.65-bin table to the four unfiltered moments on each grid. Refinement lowers both core growth rates by about \(12\%\), while filtering at fixed resolution raises them by only \(0.16\%\)--\(0.29\%\). Both initial perturbations recover the growing core mode near 28~kHz. Velocity refinement changes the core growth rate by more than the difference between the NUBEAM and bi-Maxwellian results.

For the NUBEAM fast deuterons, both BAEs draw their strongest drive from the 72~keV row. The outer and inner branches peak at \(P_\varphi/P_*=0.375\) and \(0.400\), respectively. The strongest absorption for both is in the 88~keV row. Bins centred at 64--80~keV and \(0.300\le P_\varphi/P_*\le0.475\) supply 0.75~W to the outer branch and 1.10~W to the inner branch. Tracing a sample weighted by absolute local work identifies passing deuterons with \(v_\parallel<0\) as the main contributors to the inner-branch drive there; both these passing orbits and trapped orbits supply the outer branch. Figure~\ref{fig:ion-work} groups the signed ion work by two constants of the unperturbed guiding-centre motion, \(P_\varphi\) and \(E\), summing over magnetic moment and position. Contributions from different parts of an orbit thus enter the same bin. For the core mode, thermal deuterons in bins centred at \(E\le6\)~keV absorb 9.27~W, compared with 1.39~W supplied by the entire fast population. The electron fluid supplies 9.02~W to the core mode, whereas its net work on either BAE is at most 0.14~W in magnitude.

\noindent\begin{minipage}{\linewidth}\captionsetup{type=figure}
 \centering\includegraphics[width=.91\linewidth]{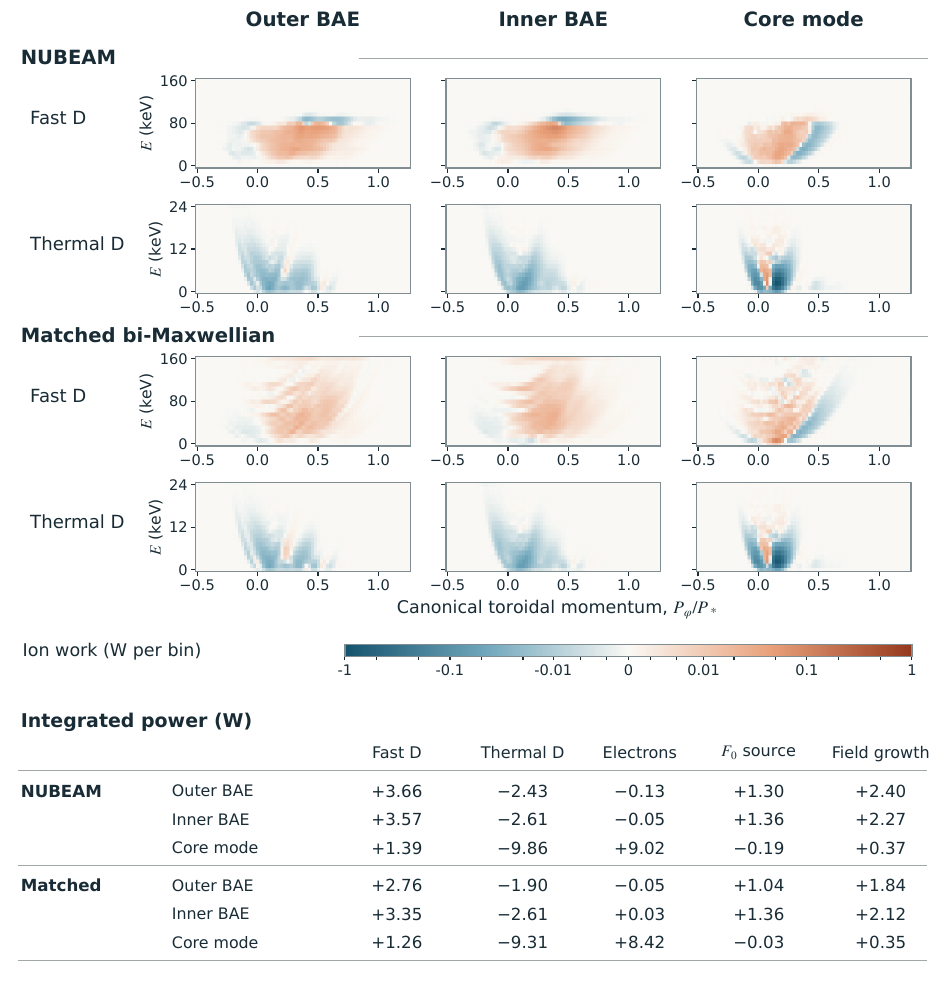}
 \caption{Species work on the outer BAE, inner BAE and core mode of Fig.~\ref{fig:d3d-modes}, each normalized to \(\max|\phi|=1\)~V. The two groups use the NUBEAM and matched bi-Maxwellian fast-ion distributions. The horizontal axis is the canonical toroidal momentum with the equilibrium flux set to zero on axis, in units \(P_*=q_{\rm D}|\Phi_{\rm pol}(0.90)-\Phi_{\rm pol}(0)|/(2\pi)\), where \(\Phi_{\rm pol}\) is the full poloidal flux. The vertical axis is orbit energy. Red denotes supply to the wave and blue denotes absorption, in watts per bin at a common colour scale. Bin centres are spaced by \(0.025P_*\) and by 8~keV (fast D) or 1.2~keV (thermal D); the top energy bin includes the tail. The displayed momentum range contains over 99.97\% of the summed absolute bin work in every panel. The table gives the integrated work of each species and the power supplied by the source that maintains the prescribed \(F_0\) (Appendix~\ref{app:theory}). Their sum can be compared with the independently evaluated magnetic-energy growth in the last column.}
 \label{fig:ion-work}
\end{minipage}\par\medskip

At the same peak potential, the energy of strongest fast-ion drive changes from 72~keV for both NUBEAM BAEs to 32 and 56~keV for the outer and inner bi-Maxwellian BAEs, respectively (Fig.~\ref{fig:ion-work}). The NUBEAM and bi-Maxwellian fast ions supply 3.66 and 2.76~W to the outer BAE, and 3.57 and 3.35~W to the inner BAE. Thermal absorption is 0.53~W weaker in the bi-Maxwellian outer-branch run and differs by less than 0.01~W between the inner-branch runs. For the matched core mode, fast deuterons supply 1.26~W, thermal deuterons absorb 9.31~W and electrons supply 8.42~W. Both distributions thus exhibit comparable and opposite electron and thermal-deuteron work in the core. These powers compare separately fitted modes at equal peak potential. For a mode with measured peak potential \(\Phi\), all its powers scale by \(|\Phi/(1~\mathrm V)|^2\). The source that maintains the prescribed \(F_0\) supplies 1.30 and 1.36~W to the NUBEAM outer and inner BAEs and absorbs 0.19~W from the core mode. Adding this independently evaluated source term to the direct species work gives the magnetic-energy growth to within 0.013~W for all six modes (Appendix~\ref{app:theory}).

Appendix~\ref{app:d3d} follows the core mode as fast-deuteron pressure is transferred to electrons and compares the zero-beam endpoint with the GTC result.

%% file: sections/conclusion.tex
\section{Conclusions}\label{sec:end}

For each isolated simple pole excited by the physical initial perturbation, the auxiliary evolution preserves its complex spatial amplitude while changing its gain and phase advance per step. A weak contribution can thus emerge in the fitted field sequence, and the inverse map gives its physical frequency and growth or damping rate. KIMEX constructs this evolution using ion charge and current moments of a generating function weighted by the prescribed distribution on real phase space. The same frequency selection therefore applies to tabulated fast-ion populations, including for a damped target.

At the weakest drive in the ITPA benchmark (50~keV), frequency selection recovers the TAE growth rate to within \(1\%\) in eight steps, about 21 times faster in wall time than physical-time CN with the same prior estimates. In the three-stream cylinder, two waves grow in physical time. Tuning \(s_0\) at fixed \(s\) makes the second least-damped resonance visible in the density response. A separate setting resolves the weaker growing wave from the same initial perturbations. For each target the fitted oscillation predicts five withheld complex density profiles on two velocity meshes.

The two DIII-D BAEs retain nearly the same frequencies and growth rates under the tested perturbations of the numerical beam distribution. In the noisy three-stream plasma the density exhibits a finite interval of oscillation near the frequency of the smooth ion-acoustic resonance. As the noise increases, the fitted damping rate and subsequent density prediction are more sensitive than the fitted frequency. Neither calculation requires velocity derivatives of the table.

For each fast-ion distribution, the core-mode candidate selected near 28~kHz in Fig.~\ref{fig:d3d-modes} grows at roughly a tenth of the inner BAE's rate. Velocity refinement changes its growth rate more than replacing the fast-ion distribution does. With the frozen-distribution source response of Eq.~\eqref{eq:frozen}, smoothing the DIII-D transport table at fixed moments has little effect on either BAE growth rate, whereas replacing it with its matched bi-Maxwellian reduces growth more strongly for the outer branch. Transferring the fast-ion pressure to the electrons lets us follow a growing core response to zero beam. Appendix~\ref{app:d3d} compares this branch with the published low-frequency mode.

The calculations cover cylindrical and axisymmetric toroidal equilibria. Coupling between toroidal harmonics still requires validation in stellarators. The ion model retains finite orbit width but omits finite-Larmor-radius averaging, which becomes important at perpendicular wavelengths comparable to the gyroradius. The massless electron closure omits kinetic electron resonances and their contribution to damping. The independent ion solves offer scope for GPU acceleration of the present CPU implementation.

Beyond plasma physics, a frequency-selective evolution could help isolate a damped global mode of a fluid jet, a radiating mode of an open optical cavity, or an overtone in the linear ringdown of a perturbed black hole. In each case one could test whether the auxiliary evolution recovers the amplitude and phase with which a specified initial disturbance excites a resonance obscured in physical time.

%% file: sections/appendix-theory.tex
\section{Guiding-centre coupling}\label{app:theory}

With equilibrium phase-space one-form \((q_s\boldsymbol A_0+p_\parallel\bhat)\cdot\dd\boldsymbol R\), the guiding-centre Hamiltonian and the velocity measure after integration over gyrophase are
\begin{equation}\label{eq:gcmeasure}
 H_{0s}=\frac{p_\parallel^2}{2m_s}+\mu B_0+q_s\phi_0,\qquad
 \dd{\cal V}_s=\frac{2\pi d_s}{m_s^2}\dd p_\parallel\dd\mu,\qquad
 d_s=B_0+\frac{p_\parallel}{q_s}\bhat\cdot\nabla\times\bhat .
\end{equation}
Here \(\dd\Lambda_s=\dd V\dd{\cal V}_s\). With \(\boldsymbol B_s^*=\boldsymbol B_0+(p_\parallel/q_s)\nabla\times\bhat\) and \(d_s=\bhat\cdot\boldsymbol B_s^*\), the bracket at fixed \(\mu\) is
\begin{equation}\label{eq:gcbracket}
 \{F,G\}_{0s}=
 \frac{\boldsymbol B_s^*}{d_s}\cdot
      \left(\nabla F\,\partial_{p_\parallel}G-\partial_{p_\parallel}F\,\nabla G\right)
 -\frac{\bhat}{q_s d_s}\cdot(\nabla F\times\nabla G).
\end{equation}
We absorb \(\apar\) into the canonical parallel momentum. The perpendicular one-form \(\alpha_s=q_s\boldsymbol A_\perp\cdot\dd\boldsymbol R\) couples to the equilibrium orbit vector \(X_{0s}=\{\cdot,H_{0s}\}_{0s}\). In these coordinates \(H_{1s}=h_{1s}-\alpha_s(X_{0s})\), with \(h_{1s}=q_s\phi-q_sp_\parallel\apar/m_s+\mu\bhat\cdot\delta\boldsymbol B\). The ion solve uses the Jacobian-weighted field forcing
\begin{equation}\label{eq:h1app}
\begin{aligned}
d_s H_{1s}
={}&d_s\left(q_s\phi+\mu\,\bhat\cdot\delta\boldsymbol B
                   -q_s p_\parallel\apar/m_s\right)
 - \frac{p_\parallel^2}{m_s}\boldsymbol A_\perp\cdot\nabla\times\bhat\\
 &+q_s\boldsymbol A_\perp\cdot(\bhat\times\boldsymbol E_0)
 -\mu\boldsymbol A_\perp\cdot(\bhat\times\nabla B_0).
\end{aligned}
\end{equation}
This polynomial in \(p_\parallel\) gives the three forcing weights in \secref{sec:solver}. The quadratic Hamiltonian contributes electric polarization, magnetic compression and the time-dependent perpendicular pullback.

For a test potential \(\eta=(\psi,\boldsymbol a)\) vanishing at the time endpoints, variation of the ion Hamiltonian gives the sources in Eq.~\eqref{eq:fieldbalance},
\begin{equation}\label{eq:ionsources}
 \int \big(\psi^*\rho_{s1}-\boldsymbol a^*\cdot\boldsymbol J_{s1}\big)\dd V\,\dd t
 =\int\!\left[f_{1s}H_{1s}[\eta]^*+
               F_{0s}\,\delta_\eta H_{2s}\right]\dd\Lambda_s\,\dd t .
\end{equation}
Here \(H_{1s}[\eta]\) is Eq.~\eqref{eq:generator} evaluated on the test potentials. The variation \(\delta_\eta\) extends conjugate-linearly from real to complex test directions. With the parallel-momentum substitution above, the drift-kinetic Hamiltonian of Refs.~\cite{hirvijoki,hirvijoki_action} has the following quadratic part before the perpendicular one-form is removed:
\begin{equation}\label{eq:h2bare}
\begin{aligned}
 h_{2s}={}&\frac{q_s^2\apar^2}{2m_s}
  +\frac12\left(\frac{\mu}{B_0}-\frac{p_\parallel^2}{m_sB_0^2}\right)
                 |\delta\boldsymbol B_\perp|^2
  -\frac{m_s}{2B_0^2}|\delta\boldsymbol E_\perp|^2\\
 &-\frac{p_\parallel}{B_0^2}
      (\delta\boldsymbol E_\perp\times\bhat)\cdot\delta\boldsymbol B_\perp .
\end{aligned}
\end{equation}
The expression is written for real fields, with \(\perp\) denoting projection perpendicular to \(\bhat\). Let \(\theta_{0s}\) denote the equilibrium one-form above, \(d_Z\) the phase-space exterior derivative at fixed \(\mu\), and \(g_s\) the vector determined by \(\iota_{g_s}d_Z\theta_{0s}=-\alpha_s\). Transforming to fixed-bracket coordinates gives
\begin{equation}\label{eq:h2pullback}
 H_{2s}=h_{2s}+g_s(h_{1s})-\tfrac12g_s\big(\alpha_s(X_{0s})\big)
 -\tfrac12(d_Z\alpha_s)(g_s,X_{0s})+\tfrac12(\partial_t\alpha_s)(g_s).
\end{equation}
Equations~\eqref{eq:ionsources}--\eqref{eq:h2pullback} include the ion polarization current.

For the power balance in Fig.~\ref{fig:ion-work}, the direct work of species \(s\) is
\(-\tfrac12\operatorname{Re}\int\boldsymbol E_1^*\cdot\boldsymbol J_{s1}\,\dd V\).
When a prescribed ion distribution varies along an equilibrium orbit, the maintaining source in Eq.~\eqref{eq:frozen} contributes
\[
 P_{\rm src}=\tfrac12\operatorname{Re}\sum_s q_s\int
 (D_{0s}F_{0s})\{\phi^*,S_s\}_{0s}\,\dd\Lambda_s .
\]
This term vanishes when the prescribed distributions are constant along unperturbed guiding-centre orbits, \(D_{0s}F_{0s}=0\). The sum of the species work and \(P_{\rm src}\) is compared with the magnetic-energy growth \(\gamma\int|\delta\boldsymbol B|^2\dd V/(2\mu_0)\).

%% file: sections/appendix-runs.tex
\section{The DIII-D core mode and the low-frequency mode}\label{app:d3d}
\begin{figure}[!htb]
 \centering\includegraphics[width=\linewidth,height=.50\textheight,keepaspectratio]{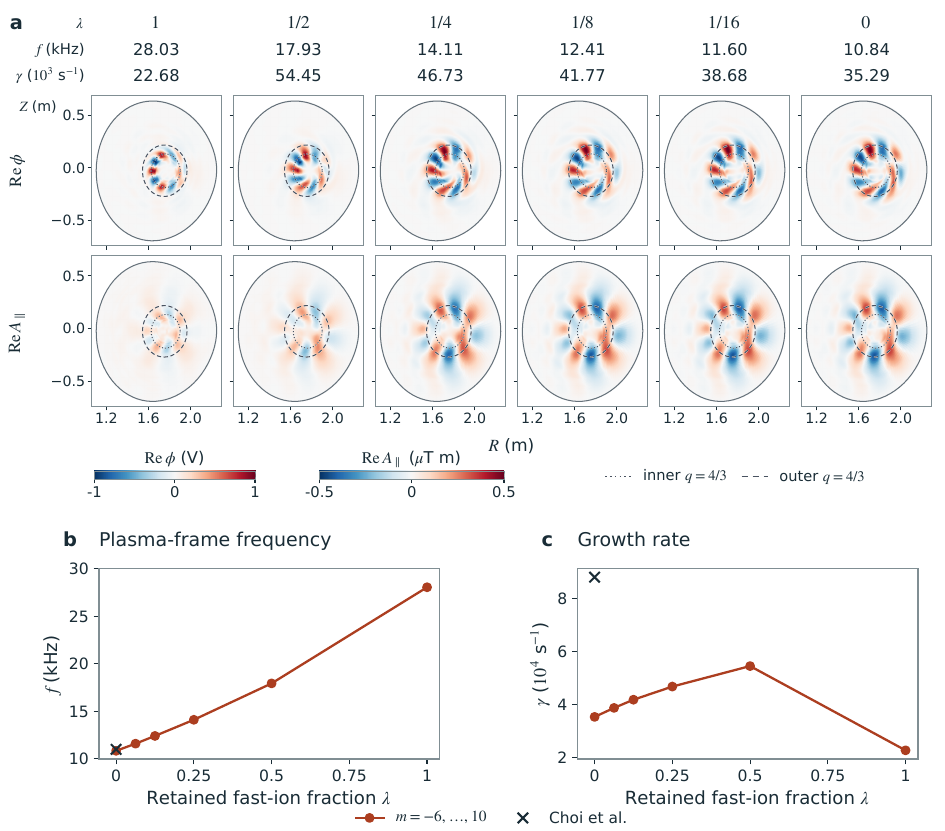}
 \caption{Core-mode continuation as the fast-deuteron pressure is transferred to electrons in DIII-D \#178631. Retained fast-ion fractions are \(\lambda=1,1/2,1/4,1/8,1/16,0\). The upper panels show the real parts of the two potentials with common scales and the two \(q=4/3\) surfaces. Below, crosses compare the plasma-frame frequency and growth rate with the zero-beam GTC calculation \cite{choi2021}.}
 \label{fig:pressure-transfer}
\end{figure}

Choi et al.\ found an \(n=3\) low-frequency mode near 11~kHz in a GTC calculation of DIII-D \#178631 without fast ions \cite{choi2021}. To test whether the 28~kHz core mode of Fig.~\ref{fig:d3d-modes} can be followed into that frequency band, we transfer fast-deuteron pressure to the electrons. The 1200~ms magnetic geometry and thermal-deuteron distribution remain fixed. If \(\lambda\) is the fraction of the original beam retained and \(p_s=(P_{\parallel s}+2P_{\perp s})/3\) includes directed flow, the equilibria satisfy
\[
 F_f^{(\lambda)}=\lambda F_{\rm NB},\qquad
 n_e=n_i+\lambda n_f,\qquad p_e=p_{\rm eq}-p_i-\lambda p_f .
\]
We set \(T_e=p_e/n_e\) and determine the electron parallel flow from Ampère's law. Along this path the near-axis electron temperature rises from 4.74 to 15.81~keV. The published GTC results do not establish whether the zero-beam electron profiles match. Figure~\ref{fig:pressure-transfer} shows six of the thirteen equilibria along this path.

Across the thirteen equilibria the smallest overlaps of adjacent mode structures are 0.966 for \(\phi\) and 0.987 for \(\apar\). The frequency decreases from 28.03~kHz at full beam to 17.93~kHz at half beam and 10.84~kHz at zero beam. At the endpoint, doubling the radial resolution from 26 to 52 cells gives 10.67~kHz; both potential overlaps exceed 0.997. The zero-beam frequency agrees closely with the GTC value, but the growth rate, \(35\,288~\srate\), is about two fifths of the reported \(88\,000~\srate\). The drive mechanism and identification with the experimental low-frequency mode \cite{heidbrinklfm} remain open.

\clearpage
\section{Electron Landau damping in a Maxwellian plasma}\label{app:generatorcheck}
The hybrid model in the main text treats ions kinetically and electrons as a massless fluid. Section~\ref{sec:cylinder} therefore uses ion-acoustic Landau damping to test the response of the kinetic ions. Here a separate one-dimensional electrostatic example illustrates the same continuous--discrete correspondence for kinetic electrons with fixed ions. The Python listing below applies the generalized Cayley map to the electron initial-value problem and recovers the poles from its electric-field sequence.

The homogeneous Maxwellian electron plasma has 22 Landau poles in the rectangle of Xie's Delves--Lyness example at \(k\lambda_D=0.5\): \(-6.1<\omega_r/\omega_p<8.2\), \(-4<\gamma/\omega_p<0\) \cite[Fig.~9.14]{xiecppbook}. Each run starts from \(S(v,0)=v\) and yields 640 electric-field samples in units \(m=|q|=v_t=\omega_p=1\).

The program below fits the positive-frequency poles with \(\omega_c=6\). Setting \(\omega_c=-6\) in a second run yields the negative-frequency poles. In the code, \texttt{rho} and \texttt{theta} denote the modulus \(g\) and phase \(\vartheta\) of \(\kappa\). We use \(g=1/4\) to limit the overall growth of the field sequence. This factor multiplies every mode equally at each step. CN is the special case \(a=2/h\), \(\omega_c=0\), \(s_0=-\overline{s}\), \(g=1\), \(\vartheta=\pi\), for which \(w(z)=(1+hz/2)/(1-hz/2)\).

Both calculations use the same matrix pencil on 96-sample windows spaced 16 steps apart. A pole must recur in three consecutive windows. Let \(u=(s+\iu kv)^{-1}\). The program evaluates ratios of Maxwellian moments \(M_j=\int F_0u^j\,\dd v\) backwards using \(M_{j-1}=sM_j+jk^2M_{j+1}\). It represents the electron generating function as \(S=cv+B(u)/(\iu k)\) and weights each coefficient of \(u^j\) in \(B\) by \(-(j+1)M_{j+2}\) in the shifted solve. At each of the time steps \(h=1/4,1/2\), the CN calculation advances the same initial perturbation in 4096 Hermite moments.
\begin{Verbatim}[fontsize=\footnotesize,baselinestretch=.92]
import numpy as np
from scipy.cluster.hierarchy import fclusterdata
from scipy.linalg import eigvals, hankel, svd

count = 640
k = 0.5
omega_c = 6  # Use -6 for negative frequencies; physical-time CN has omega_c = 0.
a = 0.5
rho, theta = 0.25, 0
s = a - 1j*omega_c
s0 = s + 16 + 8j*np.sign(omega_c)
# Physical-time CN parameters: a = 2/h, omega_c = 0,
# rho = 1, theta = pi, s = a, s0 = -s.
kappa = rho * np.exp(1j*theta)
delta = s0 - s

# Ratios of successive Maxwellian moments of u = 1/(s+i*k*v).
ratio = np.zeros(4097, complex)
next_ratio = 0j
for j in range(4096, 0, -1):
    next_ratio = 1 / (s + j*k**2*next_ratio)
    ratio[j] = next_ratio

# Store polynomial coefficients times their electric-field weights.
w0 = -ratio[1]*ratio[2]
w1 = 2*ratio[3]*w0
j = np.arange(1, count)
transfer = delta * (j+1)/j * ratio[j+2]
terms = np.zeros(count, complex)
leading = 1
field = np.ones(count, complex)
for n in range(1, count):
    response = (terms[:n].sum() - s*leading*w0) / (1-w0)
    terms[1:n+1] += transfer[:n] * terms[:n]
    terms[0] += delta*leading*w0
    terms[1] += delta*(response-s*leading)*w1
    terms[:n+1] *= kappa
    leading *= kappa
    field[n] = kappa*(field[n-1] + delta*response)

# Fit each 96-sample window and map its multipliers to frequency.
fits = []
for start in range(0, count-95, 16):
    y = field[start:start+96]
    first = np.mean(np.log(abs(y[:4])))
    last = np.mean(np.log(abs(y[-4:])))
    slope = (last-first)/(len(y)-4)
    y = (y/y[0]) * np.exp(-slope*np.arange(len(y)))
    m = len(y)//2
    H = hankel(y[:m], y[m-1:])
    U, sigma, Vh = svd(H[:, :-1], full_matrices=False)
    r = sum(sigma > 1e-13*sigma[0])
    pencil = U[:, :r].conj().T @ H[:, 1:] @ Vh[:r].conj().T
    w = eigvals(pencil/sigma[:r]) * np.exp(slope)
    with np.errstate(divide="ignore", invalid="ignore"):
        omega = 1j*(s-delta/(w/kappa-1))
    inside = ((-6.1 < omega.real) & (omega.real < 8.2) &
              (-4 < omega.imag) & (omega.imag < 0))
    fits.append(omega[inside])

# Retain poles that recur in both neighboring windows.
values = [z for left, middle, right in zip(fits, fits[1:], fits[2:])
          for z in middle if np.any(abs(left-z) < 5e-4)
                          and np.any(abs(right-z) < 5e-4)]

# Print the median frequency and damping rate of each cluster.
points = np.column_stack((np.real(values), np.imag(values)))
labels = np.ones(len(points))
if len(points) > 1:
    labels = fclusterdata(points, 0.001, criterion="distance", method="complete")
roots = [np.median(points[labels == i], axis=0) for i in set(labels)]
for frequency, damping in sorted(roots, key=lambda pair: pair[0]):
    print(f"{frequency:.10f} {damping:.10f}")
\end{Verbatim}

\begin{figure}[!htb]
\centering\includegraphics[width=.90\linewidth]{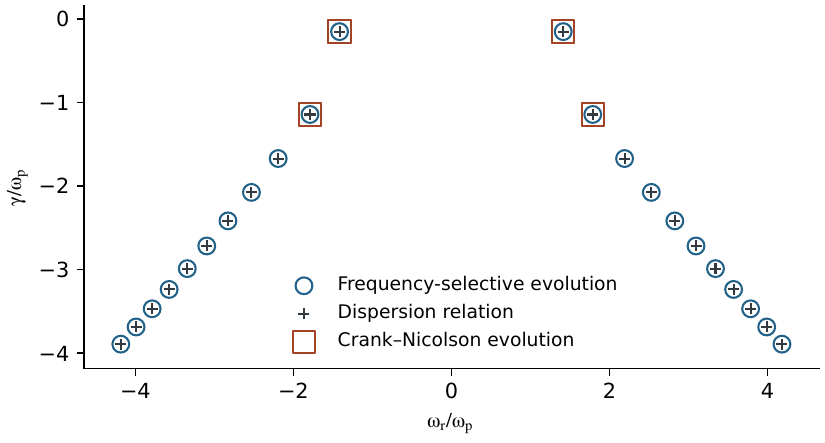}
\caption{Landau poles of Maxwellian electrons at \(k\lambda_D=0.5\). Circles mark poles recovered by frequency-selective evolution. Squares mark those recovered by Crank--Nicolson evolution. Crosses mark the zeros of the analytic dispersion function.}\label{fig:electron-search}
\end{figure}

Figure~\ref{fig:electron-search} compares the poles read from the electric field with independent zeros of the analytic dispersion function. Frequency selection resolves all 22 poles, with a maximum complex-frequency error below \(4.0\times10^{-5}\,\omega_p\). With the same readout, CN resolves the two least damped pairs. A separate CN run at \(h=0.18\) also resolves the third pair with 128-sample windows and a relative singular-value cutoff of \(10^{-15}\). Including process startup and pole extraction, the two runs together take 0.29~s for frequency selection and 0.35~s for CN (single-core medians over nine repetitions).

